\documentclass[journal]{IEEEtran}

\usepackage{amsmath,amssymb,amsthm}
\usepackage{bm}
\usepackage{cite}
\usepackage{array}
\usepackage{multirow}
\usepackage{pifont}
\newcommand{\yes}{\ding{51}}
\newcommand{\no}{\ding{55}}
\newcommand{\partly}{$\circ$}
\usepackage{graphicx}
\usepackage[dvipsnames]{xcolor}

\usepackage{microtype}
\usepackage{balance}
\usepackage[colorlinks=true, citecolor=ForestGreen, linkcolor=OliveGreen]{hyperref}

\AtBeginDocument{%
\setlength{\abovedisplayskip}{5pt}%
\setlength{\belowdisplayskip}{5pt}%
\setlength{\abovedisplayshortskip}{3pt}%
\setlength{\belowdisplayshortskip}{3pt}}
\newtheorem{theorem}{Theorem}
\newtheorem{lemma}{Lemma}
\newtheorem{corollary}{Corollary}
\newtheorem{proposition}{Proposition}
\theoremstyle{definition}

\newcommand{\E}{\mathbb{E}}
\newcommand{\Prob}{\Pr}
\newcommand{\rhob}{\bar{\rho}}

\begin{document}
\bstctlcite{IEEEexample:BSTcontrol}

\title{Error Rates of Uplink NOMA With Dynamic SIC: Exact Analysis and High-SNR Behavior}

\author{Khairi Ashour Hamdi and Abdulkarim Al Hanif%
\thanks{This work has been submitted to the IEEE for possible publication. Copyright may be transferred without notice, after which this version may no longer be accessible.}%
\thanks{K. A. Hamdi is with The University of Manchester, Manchester, U.K. (e-mail: k.hamdi@manchester.ac.uk). A. Al Hanif is with King Khalid University, Abha, Saudi Arabia (e-mail: aalhanif@kku.edu.sa).}}

\maketitle

\begin{abstract}
In uplink non-orthogonal multiple access (NOMA) with dynamic successive interference cancellation (SIC), users are decoded in order of instantaneous received power, so the uncanceled interference comes from weaker users with finite constellations and is bounded and non-Gaussian. Its peak, rather than its power, determines whether the error rate has a floor. Given the power of the decoded user, the other users are conditionally independent: each is either stronger and already canceled or weaker and still interfering. With correct decisions, putting this ordering gate inside each user's characteristic function gives the exact bit error rates (BERs) of Gray-coded PAM and square QAM and the symbol error rates of PSK and square QAM, for each user and SIC stage, without summing over decoding orders. The results hold for Rayleigh fading, any number of users with unequal mean powers, maximum ratio combining over $N_{\mathrm r}$ antennas, and imperfect channel estimates. With fixed transmit powers and correct decisions, every stage before the last has an error floor, except BPSK with one weaker PSK user, where the diversity order is $N_{\mathrm r}/2+1/4$ and a Gaussian interference model predicts a false floor. Hence, with three or more users, every user's average BER has a floor. The floor of stage~1 falls with the gap between the largest mean power and the others like a BER of diversity order $N_{\mathrm r}$. With error propagation and BPSK, we give the exact BER of stage~2 and two-sided bounds for the later stages.
\end{abstract}

\section{Introduction}

\IEEEPARstart{I}{n} uplink power-domain non-orthogonal multiple access (NOMA), several users share one time and frequency resource, and the base station (BS) separates them by successive interference cancellation (SIC). With dynamic SIC, the BS orders the users by their instantaneous received powers and decodes the strongest first \cite{PatelHoltzman1994}. With a fixed order set by the mean powers, the bit error rate (BER) of the users decoded before the last has an error floor, because the interferer is stronger than the decoded user with a probability that does not fall with the signal-to-noise ratio (SNR) \cite{Zhang2026}, and wrong decisions pass it on to the later users \cite{Kara2018,AlaaEldin2025}.

\emph{Why dynamic SIC is hard.} With a fixed order, a Rayleigh interferer of fixed mean power is complex Gaussian given its symbol, also after maximum ratio combining (MRC), and the BER follows by averaging over the symbols \cite{AlaaEldin2025}. The same holds with error propagation: given the symbols and the channels of the decoded users, the noise and interference of all stages are jointly Gaussian. With dynamic SIC, an interferer is weaker than the decoded user, so its amplitude is truncated and tied to the decoded power. The interference is bounded and not Gaussian, and its peak relative to the decision distance, rather than its power alone, determines whether the BER has a floor; the usual Gaussian model misses this and can predict a false floor (Fig.~\ref{fig:kappa} and Section~\ref{sec:gauss}). For the same reason the decision variables of different stages are not jointly Gaussian when weaker users remain (Lemma~\ref{lem:iso}).

\emph{Related work.} Table~\ref{tab:lit} compares the closest works. Analyses of dynamic SIC based on the signal-to-interference-plus-noise ratio (SINR) give the outage probability \cite{Gao2017,Gao2018,Wang2018,Lusvarghi2022}, or the BER \cite{PatelHoltzman1994}, with Gaussian interference; they integrate the joint density of the powers over the region of each decoding order \cite{Gao2017,Gao2018,Wang2018} or use the density of the ordered powers \cite{PatelHoltzman1994,Lusvarghi2022}, and sum over the stages. Most BER analyses with finite constellations use a fixed order \cite{Kara2018,AlaaEldin2025}; joint maximum-likelihood detection removes the floor, at a complexity that grows with the product of the constellation sizes \cite{Semira2021}. With dynamic SIC and finite constellations, \cite{LiG2024} evaluates the BER numerically for two users with on--off keying, and the only analytical uncoded BER in radio fading that we know of, \cite{Zhang2026}, is approximate, for two single-antenna users with a transmit power that follows the rank. In the downlink, exact BERs are known for any number of users \cite{Yahya2021,AlHanif2024}. For NOMA, most known diversity orders are outage orders with Gaussian codebooks \cite{Ding2014,Do2020}, and we know of none for the uncoded BER of power-domain NOMA with dynamic SIC.

For error propagation, the known exact results assume fixed channel gains \cite{LiuBeaulieu2021}, or decorrelating decision feedback with at least as many antennas as users \cite{PrasadVaranasi2004}; in fading, the analyses neglect the channel phases \cite{Kara2018} or are approximate \cite{LiuTCOM2022,Zhang2026,Haci2017,AlaaEldin2025,AlaaEldin2026}, some with a Gaussian residual \cite{Haci2017,AlaaEldin2025} whose channel is taken as independent of the event that caused the wrong decision \cite{AlaaEldin2025}. However, a wrong decision is most likely when the signals nearly cancel, so it is tied to the next decision (Section~\ref{sec:errprop}), as \cite{AlDweik2024BER} notes for the noise after SIC. With imperfect channel state information (CSI), a canceled user leaves its estimation error even when its decision is correct \cite{PatelHoltzman1994,Gao2018,Ozduran2024}.

\begin{table*}[t]
\caption{Closest Analyses of Uplink NOMA With SIC (\yes: yes; \partly: partly, see notes; \no: no; --: not applicable)}
\label{tab:lit}
\centering
\footnotesize
\setlength{\tabcolsep}{3pt}
\renewcommand{\arraystretch}{1.15}
\makebox[\textwidth][c]{%
\begin{tabular}[c]{@{}l*{11}{c}c@{}}
\hline
 & \cite{Gao2017} & \cite{Gao2018} & \cite{Wang2018} & \cite{Lusvarghi2022} & \cite{Kara2018} & \cite{AlaaEldin2025} & \cite{LiG2024} & \cite{Zhang2026} & \cite{Haci2017} & \cite{LiuBeaulieu2021} & \cite{LiuTCOM2022} & \textbf{This paper}\\
\hline
Dynamic ordering & \yes & \yes & \yes & \yes & \no & \no & \yes & \yes & \no & \no & \no & \yes \\
Any number of users & \partly & \partly & \yes & \yes & \no & \yes & \no & \partly & \yes & \no & \no & \yes \\
$N_{\mathrm r}>1$ antennas & \no & \no & \no & \no & \no & \yes & \no & \no & \no & \no & \no & \yes \\
Imperfect CSI & \no & \yes & \no & \no & \no & \no & \no & \no & \no & \no & \no & \yes \\
Finite-alphabet interference & \no & \no & \no & \no & \yes & \yes & \yes & \yes & \no & \yes & \yes & \yes \\
Error rate (BER/SER) & \no & \no & \no & \no & \yes & \yes & \yes & \yes & \yes & \yes & \yes & \yes \\
Error propagation & -- & -- & -- & -- & \yes & \yes & \no & \yes & \yes & \yes & \yes & \partly \\
Exact & \partly & \partly & \partly & \partly & \partly & \partly & \yes & \no & \no & \yes & \partly & \yes \\
\hline
\end{tabular}%
\hspace{2em}%
\begin{minipage}[c]{0.25\textwidth}
\raggedright
Notes: \cite{Gao2017,Gao2018,Wang2018,Lusvarghi2022} stage events taken as independent; \cite{Wang2018} noise neglected; \cite{Lusvarghi2022,LiuTCOM2022} exact for stage~1 only; \cite{Kara2018} channel phases neglected; \cite{AlaaEldin2025} exact for stage~1, $Q$-function approx.; \cite{Gao2018,Zhang2026} closed forms for 2 users, \cite{Gao2017} for 3; this paper: with error propagation, exact at stage~2 for BPSK, bounds later.
\end{minipage}}

\end{table*}

\emph{Approach.} The analyses above order the powers first: they average over the $N!$ decoding orders, or over the joint density of the ordered powers, whose entries are dependent. We instead condition only on the received power $y$ of the user of interest. Given $y$, each other user is either stronger and already canceled or weaker and still interfering, which a unit step, the ordering gate, describes, and the users are conditionally independent, exactly, since they fade independently; a similar split, given an ordered power and the users above it, underlies the analyses of generalized selection combining \cite{Nam2014}. Moving each gate inside the characteristic function (CHF) of its user gives the order-gated CHF (OGCF), and the product of the OGCFs is the CHF of the finite-alphabet interference, averaged in one step over which users are stronger. A transform lemma \cite{Hamdi2010FT,AlHanif2024} then gives the error rate with a kernel of the user of interest alone, and the average over $y$ is that of a single link.

\emph{Contributions.}
\begin{enumerate}
\item \emph{An exact analytical framework for dynamic ordering} (Sections~\ref{sec:framework} and~\ref{sec:esterr}). With correct decisions, the product of the OGCFs gives the exact BER of Gray-coded PAM and square QAM and the symbol error rate (SER) of PSK and square QAM of any user and SIC stage, for any number of users with unequal mean powers, MRC over $N_{\mathrm r}$ antennas and minimum mean square error (MMSE) channel estimates, with no sum over decoding orders. With PSK for all users, a system with imperfect CSI is exactly one with perfect CSI and lower mean powers, also with error propagation.
\item \emph{High-SNR error floors and diversity under dynamic SIC} (Section~\ref{sec:highsnr}). With correct decisions, the normalized peak interference $\kappa$, the peak relative to the decision distance, gives a stage an error floor if $\kappa>1$ and none if $\kappa\le1$. For the considered constellations and fixed transmit powers, every stage before the last has $\kappa>1$, except BPSK with one weaker PSK user ($\kappa=1$), where the diversity order is $N_{\mathrm r}/2+\tfrac14$ and a Gaussian interference model predicts a false floor. Hence, with three or more users, every user's average BER has a floor. The floor of stage~1 falls with the gap between the largest mean power and the others like a BER of diversity order $N_{\mathrm r}$.
\item \emph{Wrong decisions tied to the next decision} (Section~\ref{sec:errprop}). With error propagation and BPSK, we give the exact BER of stage~2, for any number of users and antennas; to our knowledge, this is the first exact BER with error propagation for dynamic SIC in uplink NOMA with fading. Two-sided bounds for the later stages are close when a mean-power gap makes the earlier stages reliable. For two BPSK users, error propagation gives the last stage the diversity order $N_{\mathrm r}/2+\tfrac14$ of the first.
\end{enumerate}

\emph{Scope.} The analysis assumes Rayleigh fading, fixed transmit powers, MRC-SIC reception and uncoded synchronous symbols (Section~\ref{sec:model}). Here, exact means an integral with no approximation, evaluated numerically.
\section{System Model}\label{sec:model}

A BS with $N_{\mathrm r}$ antennas serves $N$ single-antenna users. Bold letters are vectors or matrices, and $(\cdot)^{\mathsf H}$ is the conjugate transpose. The users are symbol synchronous.

\subsection{Fading and Channel Estimation}\label{sec:estimation}\label{sec:fading}

The channels are Rayleigh fading, independent across users and antennas, and so isotropic \cite[App.~A]{TseViswanath2005}: the direction of each channel vector is uniform and independent of its norm, and the phases are uniform and independent of the powers. All powers are normalized by the noise power per antenna. The channel of user $l$ stays constant over a block of pilots and data. Its mean power per antenna, $\Omega_l$, includes transmit power, path loss and shadowing. With orthogonal pilots and known $\Omega_l$, the BS forms the MMSE estimate $\hat{\bm h}_l$, and $\bm h_l=\hat{\bm h}_l+\bm\epsilon_l$ \cite{Gao2018}, where the error $\bm\epsilon_l$ is complex Gaussian with variance $\sigma_l^2$ per antenna and independent of the other errors and of all estimates. So $\hat{\bm h}_l$ is complex Gaussian with zero mean and covariance $\rhob_l\bm I$, $\rhob_l=\Omega_l-\sigma_l^2$, and isotropic. Perfect CSI is the case $\sigma_l=0$, with $\hat{\bm h}_l=\bm h_l$; with $\sigma_l>0$ the CSI is imperfect. With pilots of total energy $\tau$ times that of a data symbol, $\sigma_l^2=\Omega_l/(1+\tau\Omega_l)$, so $\sigma_l^2\to1/\tau$ at high SNR.

\subsection{Received Signal, Dynamic SIC and the Tagged User}\label{sec:tagged}

\subsubsection{Composite Received Signal}
The BS applies a matched filter and samples once per symbol, with no intersymbol interference. A sample is
\begin{equation}
\bm r=\sum_{l}\bm h_l\,s_l+\bm w,
\label{eq:composite}
\end{equation}
where the symbols $s_l$ are independent across users and equiprobable, with zero mean and unit average energy, and $\bm w$ is complex Gaussian noise of unit power per antenna. In polar form, $s_l=c_l\,e^{j\phi_l}$, with the amplitude $c_l=|s_l|$ and the phase $\phi_l$, so $\E[c_l^2]=1$.

\subsubsection{Dynamic SIC}
The BS orders the users by their instantaneous received powers; here these are the estimated powers $X_l=\|\hat{\bm h}_l\|^2$, gamma distributed with shape $N_{\mathrm r}$ and scale $\rhob_l$, with the density and the complementary cumulative distribution function\begin{equation}
\begin{gathered}
f_l(x)=\frac{x^{N_{\mathrm r}-1}e^{-x/\rhob_l}}{\Gamma(N_{\mathrm r})\,\rhob_l^{N_{\mathrm r}}},\\
\bar F_l(x)=e^{-x/\rhob_l}\sum_{i=0}^{N_{\mathrm r}-1}\frac{(x/\rhob_l)^i}{i!},
\end{gathered}
\label{eq:gamma}
\end{equation}
and the cumulative distribution function (CDF) $F_l=1-\bar F_l$. The BS decodes the strongest user first, after MRC with its channel estimate, subtracts its reconstructed signal $\hat{\bm h}_l\hat s_l$, where $\hat s_l$ is the symbol used to cancel user $l$, and repeats. Since the order uses the estimates, the analysis includes the ordering errors caused by estimation errors.

\subsubsection{The Tagged User}
The stage at which a user is decoded changes with the channels. So we tag one user, labeled $0$, with power $X_0$ and symbol $s_0$, and follow it to its decision, whatever its stage; $X_0$ is not an ordered quantity. User $l$ is \emph{stronger} than user $0$ if $X_l>X_0$, and is then decoded and canceled first; it is \emph{weaker} if $X_l<X_0$, and then still interferes. The combiner output of user $0$ has four parts: its own signal; the interference of the weaker users, with their finite-alphabet symbols; what the canceled stronger users leave; and the noise. So, with the unit step $\mathrm u(x)$, the BS decides the symbols of user $0$ from\begin{multline}
r_0=\frac{\hat{\bm h}_0^{\mathsf H}}{\|\hat{\bm h}_0\|}\Big[\bm r-\sum_{l\neq0}\mathrm u(X_l-X_0)\,\hat{\bm h}_l\,\hat s_l\Big]\\
=\big(\sqrt{X_0}+\epsilon'_0\big)s_0+\sum_{l\neq0}\mathrm u(X_0-X_l)\big(\sqrt{X_lB_l}\,e^{j\theta_l}+\epsilon'_l\big)s_l\\
+\sum_{l\neq0}\mathrm u(X_l-X_0)\Big[\sqrt{X_lB_l}\,e^{j\theta_l}\big(s_l-\hat s_l\big)+\epsilon'_l\,s_l\Big]+w,
\label{eq:mf}
\end{multline}
where $\epsilon'_l=\hat{\bm h}_0^{\mathsf H}\bm\epsilon_l/\|\hat{\bm h}_0\|$ and $w=\hat{\bm h}_0^{\mathsf H}\bm w/\|\hat{\bm h}_0\|$ are the estimation error of user $l$ and the noise after the combiner, and user $l$ reaches the combiner with the fraction
\begin{equation}
B_l=\frac{|\hat{\bm h}_0^{\mathsf H}\hat{\bm h}_l|^2}{\|\hat{\bm h}_0\|^2\,\|\hat{\bm h}_l\|^2}
\label{eq:B}
\end{equation}
of its power and with the relative phase $\theta_l=\arg(\hat{\bm h}_0^{\mathsf H}\hat{\bm h}_l)$. The \emph{ordering gate} $\mathrm u(X_0-X_l)$ is $1$ when user $l$ is weaker and $0$ when it has been canceled; ties have probability zero, and the stage of user $0$ is one plus the number of stronger users. Since \eqref{eq:mf} holds at any stage and any user can be tagged, the analysis of user $0$ covers all users.

\subsubsection{Perfect and Imperfect SIC}
SIC is \emph{perfect} when the CSI is perfect, $\epsilon'_l=0$, and every canceled symbol is correct, $\hat s_l=s_l$: then the third sum of \eqref{eq:mf} is zero, and no error propagates. SIC is imperfect for two reasons, which can act alone or together. \emph{Imperfect CSI} leaves the estimation error $\epsilon'_ls_l$ of a canceled user even when its decision is correct. \emph{Error propagation}, called SIC errors \cite{Kara2018} or imperfect SIC \cite{AlaaEldin2025} in BER analyses, is the effect of a wrong decision at an earlier stage: it leaves the residual $\sqrt{X_lB_l}\,e^{j\theta_l}(s_l-\hat s_l)$ at all later stages. The \emph{practical receiver} cancels using its own decisions, with perfect or imperfect CSI; its error rates are those \emph{with error propagation}. The error rates \emph{with correct decisions} are those of a receiver that cancels the true symbols. The common model of imperfect SIC, in which a fixed fraction of the canceled power remains \cite{Agrawal2002,Ozduran2024}, describes imperfect CSI only on average and cannot describe error propagation, whose residual depends on the symbols.

\subsubsection{Key Properties}
Four properties of \eqref{eq:mf} make the method exact; Section~\ref{sec:framework} uses P1--P3 and the noise in P4.
\begin{itemize}[\IEEEsetlabelwidth{P4)}]
\item[P1)] \emph{Order by norms:} the order uses only the norms $X_l$, and the channels are isotropic. So $B_l$, beta distributed with parameters $(1,N_{\mathrm r}-1)$ ($B_l=1$ for $N_{\mathrm r}=1$), and the uniform phase $\theta_l$ are independent of each other, of all powers, of $\hat{\bm h}_0$, of the order and across users.
\item[P2)] \emph{One gate per user:} each gate depends only on $X_0$ and $X_l$, so, given $X_0$, the users are independent.
\item[P3)] \emph{Uniform phase:} $\theta_l$ is independent of $s_l$, so $\vartheta_l=\theta_l+\phi_l$ is uniform and independent of all else; only $c_l$ remains.
\item[P4)] \emph{Gaussian noise and estimation errors:} the noise of \eqref{eq:composite} and each $\bm\epsilon_l$ are Gaussian, isotropic and independent of all estimates, so, given the symbols, $w$ and the $\epsilon'_l$ form one complex Gaussian term, of variance $\nu$ in \eqref{eq:dist}. With a correct decision, a canceled user leaves only $\epsilon'_ls_l$, whose variance does not depend on $X_l$.
\end{itemize}

\subsection{Modulations}\label{sec:rings}

Different users may use different linear modulations. For the tagged user we give the BER of Gray-coded $M$-PAM and square $M$-QAM, including BPSK and QPSK, and the SER of $M$-PSK and square $M$-QAM with minimum-distance decisions. By P3, an interfering user enters only through its amplitude $c_l$, so the average runs over the distinct values $c_{l,m}$ of $c_l$, with probabilities $p_{l,m}$ and $\sum_mp_{l,m}c_{l,m}^2=1$, one value for $M$-PSK. The levels of a PAM symbol, and of each component of a square QAM symbol, are $\pm d,\pm3d,\dots,\pm(L-1)d$, with $L=M$ and $d^2=3/(M^2-1)$ for PAM, and $L=\sqrt M$ and $d^2=3/[2(M-1)]$ for QAM; for 16-QAM, $c_{l,m}^2=0.2$, $1$ and $1.8$ with $p_{l,m}=\tfrac14$, $\tfrac12$ and $\tfrac14$. The tagged user also enters only through amplitudes: $c_0$ and, for square QAM, the amplitudes $c_{0,\mathrm I}$ and $c_{0,\mathrm Q}$ of its components, $c_0^2=c_{0,\mathrm I}^2+c_{0,\mathrm Q}^2$, each equally likely to be $d,3d,\dots,(L-1)d$.

\subsection{Conditional Error Probability}\label{sec:margin}

We write \eqref{eq:mf} as $r_0=\sqrt{X_0}\,s_0+\tilde I+R+W$, with the \emph{disturbance} made of the interference $\tilde I$ of the weaker users, the residual $R$ of the wrong decisions (third sum of \eqref{eq:mf} without $\epsilon'_l$), and $W=w+\sum_l\epsilon'_ls_l$, which collects the noise and the estimation errors of \eqref{eq:mf}:
\begin{equation}
\begin{aligned}
\tilde I&=\sum_{l\neq0}\mathrm u(X_0-X_l)\sqrt{X_lB_l}\,c_l\,e^{j\vartheta_l},\\
\nu&=\operatorname{Var}(W\,|\,\text{symbols})=1+\sum_l\sigma_l^2c_l^2 ,
\end{aligned}
\label{eq:dist}
\end{equation}
where $\vartheta_l$ is the uniform phase of P3, and the sum in $\nu$ includes $l=0$. Given the powers, fractions, phases and symbols, $W$ is circularly symmetric complex Gaussian (P4). With correct decisions $R=0$, and the probabilities below hold; Section~\ref{sec:errprop} treats $R\neq0$.

\emph{Bit errors.} The bits of PAM, and of each component of square QAM, are decided from the in-phase (or quadrature) part of $r_0$; by circular symmetry (P3), the two parts of the disturbance have the same distribution. Each boundary of the transmitted level lies at a \emph{decision distance} $D_i\sqrt{X_0}$ from it, with $D_0$ the smallest ($D_0=1$ for BPSK; Section~\ref{sec:ber}). By symmetry, take the boundary on the positive side: the disturbance crosses it when $\operatorname{Re}\{\tilde I+W\}>D_i\sqrt{X_0}$, with probability $\tfrac12\operatorname{erfc}(\Lambda_i)$ given $\tilde I$ and $\nu$, since the in-phase part of $W$ has variance $\tfrac12\nu$; here
\begin{equation}
\Lambda_i=\frac{D_i\sqrt{X_0}-I}{\sqrt\nu},\qquad I=\operatorname{Re}\{\tilde I\}.
\label{eq:margin}
\end{equation}
The \emph{margin} $D_i\sqrt{X_0}-I$ is negative if the interference alone crosses the boundary.

\emph{Symbol errors.} For PSK and QAM a symbol error occurs when the disturbance leaves the decision region, which is bounded by straight lines; its probability is built from the probabilities $\Prob\{|\tilde I+W|>r\}$ that it leaves a circle (Section~\ref{sec:2d}).

The error rates follow by averaging these probabilities over the other users and $c_0$ given $X_0$, and then over $X_0$. In Section~\ref{sec:framework}, with perfect SIC, $R=0$, $W=w$ and $\nu=1$.
\section{Error Rates With Perfect SIC}\label{sec:framework}

\subsection{Transform Lemma}\label{sec:lemma}

\begin{lemma}[Transform lemma]\label{lem:gate}
Let $\tilde I$ be complex and $\nu\ge1$, random and possibly dependent, and, given them, let $W$ be circularly symmetric complex Gaussian with variance $\nu$. Let
\begin{equation}
C(\omega)=\E\big[\cos\big(\omega\operatorname{Re}\{\tilde I\}\big)\,e^{-\omega^2\nu/4}\big],
\label{eq:PsiZ}
\end{equation}
which, under either condition below, is the CHF of the in-phase part of the disturbance $\tilde I+W$.
\begin{enumerate}
\item[(a)] If $(-\tilde I,\nu)$ has the same distribution as $(\tilde I,\nu)$ and $\E|\tilde I|<\infty$, then for $b>0$
\begin{multline}
\Prob\{\operatorname{Re}\{\tilde I+W\}>b\}=\E\Big[\tfrac12\operatorname{erfc}\Big(\frac{b-\operatorname{Re}\{\tilde I\}}{\sqrt\nu}\Big)\Big]\\
=\frac12-\frac1\pi\int_0^\infty\sin(\omega b)\,C(\omega)\,\frac{d\omega}\omega .
\label{eq:lema}
\end{multline}
\item[(b)] If $(e^{j\beta}\tilde I,\nu)$ has the same distribution as $(\tilde I,\nu)$ for every angle $\beta$, then for $r>0$
\begin{multline}
\Prob\{|\tilde I+W|>r\}=\E\Big[Q_1\Big(\sqrt{2/\nu}\,|\tilde I|,\sqrt{2/\nu}\,r\Big)\Big]\\
=1-\int_0^\infty rJ_1(\omega r)\,C(\omega)\,d\omega ,
\label{eq:lemb}
\end{multline}
where $Q_1$ is the Marcum $Q$-function and $J_n$ the Bessel function of the first kind of order $n$.
\end{enumerate}
\end{lemma}

\begin{proof}
(a) Given $\tilde I$ and $\nu$, the in-phase part $X$ of $\tilde I+W$ is Gaussian with mean $\operatorname{Re}\{\tilde I\}$ and variance $\tfrac12\nu$, which gives the erfc term. By the symmetry, $X$ and $-X$ have the same distribution, so $C$ is the CHF of $X$, $\E[\cos(\omega|X|)]=C(\omega)$, and $\Prob\{X>b\}=\tfrac12\Prob\{|X|>b\}$. The Gil-Pelaez formula for the nonnegative $|X|$ \cite[eq.~(6)]{Hamdi2010FT}, $\Prob\{|X|\le b\}=\frac2\pi\int_0^\infty\sin(\omega b)\,C(\omega)\,d\omega/\omega$, then gives \eqref{eq:lema}. (b) Given $\tilde I$ and $\nu$, $|\tilde I+W|$ is Rician, which gives the $Q_1$ term \cite[eq.~(4.34)]{SimonAlouini2005}, and, by \cite[eqs.~(10.22.67), (10.22.1)]{NIST2010}, $1-Q_1(a,c)=c\int_0^\infty e^{-t^2/2}J_0(at)J_1(ct)\,dt$. With $t=\omega\sqrt{\nu/2}$, the mean of $1-Q_1$ is that of $\int_0^\infty rJ_1(\omega r)J_0(\omega|\tilde I|)e^{-\omega^2\nu/4}d\omega$. Under (b) the angle of $\tilde I$ can be taken uniform and independent of $|\tilde I|$ and $\nu$, so $C(\omega)=\E[J_0(\omega|\tilde I|)e^{-\omega^2\nu/4}]$ \cite[eq.~(10.9.1)]{NIST2010}; the integrand is at most $re^{-\omega^2/4}$ \cite[eq.~(10.14.1)]{NIST2010}, so the mean can be taken inside.
\end{proof}

Both conditions hold for $\tilde I+W$ of \eqref{eq:dist}, since each weaker user has a uniform phase (P3) and $\nu$ depends only on the amplitudes $c_l$.

\subsection{Order-Gated Characteristic Functions}\label{sec:ogcf}

\begin{proposition}[Order-gated CHF (OGCF)]\label{prop:ogcf}
Given $X_0=y$, with perfect CSI, the function $C$ of Lemma~\ref{lem:gate} is $C(\omega;y)=e^{-\omega^2/4}\,\Phi(\omega;y)$, with
\begin{equation}
\Phi(\omega;y)=\prod_{l\neq0}\Phi_l(\omega;y).
\label{eq:Phi}
\end{equation}
The factor of user $l$, its OGCF, is $\Phi_l=\Phi_l^{\mathrm s}+\Phi_l^{\mathrm w}$, with the parts for user $l$ stronger and weaker,
\begin{equation}
\begin{aligned}
\Phi_l^{\mathrm s}(\omega;y)&=\bar F_l(y),\\
\Phi_l^{\mathrm w}(\omega;y)&=\sum_mp_{l,m}\,\psi_l(\omega c_{l,m};y),
\end{aligned}
\label{eq:G}
\end{equation}
with the amplitudes $c_{l,m}$ of user $l$ and their probabilities $p_{l,m}$ (Section~\ref{sec:rings}), where
\begin{equation}
\psi_l(a;y)=e^{-a^2\rhob_l/4}\Big[1-Q_{N_{\mathrm r}}\Big(ja\sqrt{\rhob_l/2},\sqrt{2y/\rhob_l}\Big)\Big]
\label{eq:cor}
\end{equation}
is the gated CHF of the channel of user $l$, and $Q_n$ is the generalized Marcum $Q$-function of order $n$.
\end{proposition}

\begin{proof}
Given $y$, $C(\omega;y)=e^{-\omega^2/4}\E[e^{j\omega I}\,|\,y]$, with $I=\operatorname{Re}\{\tilde I\}$. Since a gate is $0$ or $1$, $e^{j\omega\mathrm u(y-X_l)x}=\mathrm u(X_l-y)+\mathrm u(y-X_l)\,e^{j\omega x}$, so $C(\omega;y)$ is the mean of
\begin{multline}
e^{-\frac{\omega^2}4}\prod_{l\neq0}\Big[\mathrm u(X_l-y)\\
+\mathrm u(y-X_l)\,e^{j\omega\sqrt{X_lB_l}\,c_l\cos\vartheta_l}\Big].
\label{eq:prodgiven}
\end{multline}
By P2, the mean of this product is the product of the means. Write $\hat{\bm h}_l=\sqrt{X_l}\,\bm u_l$, with $\bm u_l$ uniform on the unit sphere and independent of $X_l$, $\bm u_0$ and $\phi_l$ (Section~\ref{sec:estimation}). By \eqref{eq:B}, $\sqrt{B_l}\cos\vartheta_l=\operatorname{Re}\{e^{j\phi_l}\bm u_0^{\mathsf H}\bm u_l\}$, one real coordinate of a point uniform on the unit sphere of $\mathbb R^{2N_{\mathrm r}}$, whose CHF is $\mathcal J_{N_{\mathrm r}}$ by Poisson's integral \cite[eq.~(10.9.4)]{NIST2010}, with
\begin{equation}
\mathcal J_n(a)=\frac{(n-1)!\,J_{n-1}(a)}{(a/2)^{n-1}}={}_0F_1\big({-};n;-a^2/4\big)
\label{eq:calJ}
\end{equation}
\cite[eq.~(10.16.9)]{NIST2010}, $\mathcal J_1=J_0$ and $\mathcal J_n(0)=1$. So the factor of user $l$ is
\begin{equation}
\Phi_l(\omega;y)=\E\big[\mathrm u(X_l-y)+\mathrm u(y-X_l)\,\mathcal J_{N_{\mathrm r}}\big(\omega c_l\sqrt{X_l}\big)\big].
\label{eq:factor}
\end{equation}
Averaged over the amplitudes $c_l$, the terms with $\mathrm u(X_l-y)$ and $\mathrm u(y-X_l)$ give $\Phi_l^{\mathrm s}$ and $\Phi_l^{\mathrm w}$ of \eqref{eq:G}, with $\bar F_l(y)=\E[\mathrm u(X_l-y)]$ and $\psi_l(a;y)=\E[\mathrm u(y-X_l)\,\mathcal J_{N_{\mathrm r}}(a\sqrt{X_l})]$, which is \eqref{eq:cor} for the density \eqref{eq:gamma} (Appendix~\ref{app:master}).
\end{proof}

The gated CHF \eqref{eq:cor} is real, with the series \eqref{eq:rayseries} of Appendix~\ref{app:master}; as $y\to\infty$ it tends to $e^{-a^2\rhob_l/4}$, a Gaussian term of the full power, as in fixed-order SIC \cite{AlaaEldin2025}.

\subsection{Bit and Symbol Error Rates}\label{sec:ber}\label{sec:2d}

The BER of PAM and square QAM is a fixed sum of the erfc terms of \eqref{eq:margin} \cite{ChoYoon2002},
\begin{equation}
P_b=\sum_i A_i\, \E\big[\operatorname{erfc}(\Lambda_i)\big],
\label{eq:ber}
\end{equation}
where $A_i$ and $D_i$ depend only on the constellation. With $d$ and $L$ of Section~\ref{sec:rings}, $D_i=(2i+1)d$, and the weights $A_i$, means over the transmitted levels, are given in \cite[eqs.~(9), (10)]{ChoYoon2002} for PAM and \cite[eqs.~(14), (16)]{ChoYoon2002} for square QAM. For BPSK and QPSK, $A_0=\tfrac12$, with $D_0=1$ and $\sqrt{1/2}$; for 16-QAM, $(A_0,A_1,A_2)=(\tfrac38,\tfrac14,-\tfrac18)$. Equation \eqref{eq:ber} needs a symmetric disturbance that is independent of the desired symbol, as with perfect CSI.

The SER is also what an earlier stage passes on to the later stages, since a wrong symbol, not a wrong bit, sets the residual (Proposition~\ref{prop:prop}). It needs the complex disturbance $\tilde I+W$. Given $y$ and $s_0$, each weaker user adds a term with uniform phase, so $\tilde I+W$ is circularly symmetric, and Craig's polar form \cite[eq.~(4.2)]{SimonAlouini2005} holds although the disturbance is not Gaussian.

\begin{theorem}[Error rates given the power]\label{thm:master}\label{prop:2d}
Given its power $y$, the error rates of user $0$, averaged over the other users, and so over the stage at which it is decoded, are as follows, with $\Phi$ of Proposition~\ref{prop:ogcf}.
\begin{enumerate}
\item[(a)] For Gray-coded PAM and square QAM, with the kernel
\begin{equation}
g_{\mathrm b}(\omega;y)=\sum_iA_i\sin\big(\omega D_i\sqrt y\big),
\label{eq:gb}
\end{equation}
the BER is
\begin{equation}
P_b(y)=\frac12-\frac2\pi\int_0^\infty e^{-\omega^2/4}g_{\mathrm b}(\omega;y)\,\Phi(\omega;y)\,\frac{d\omega}{\omega}.
\label{eq:cond}
\end{equation}
\item[(b)] For $M$-PSK and square $M$-QAM, the SER is
\begin{equation}
P_{\mathrm s}(y)=\frac{M-1}M+\int_0^\infty g_{\mathrm s}(\omega;y)\,\Phi(\omega;y)\,d\omega ,
\label{eq:ser}
\end{equation}
with the kernel of user $0$
\begin{equation}
g_{\mathrm s}(\omega;y)=-\frac{e^{-\omega^2/4}}{2\pi\omega}\,\E\Big[\sum_{p}z\,K(z,\alpha_p)\Big],
\label{eq:gs}
\end{equation}
where the sum runs over the straight pieces $p$ (segments or half-lines) of the boundary of the decision region of $s_0$. Each piece starts at the foot of the perpendicular from $s_0$, at distance $D$, and ends at angle $\alpha_p$ from it ($\alpha_p=\pi/2$ for a half-line); the mean is over the constellation points. Here $z=\omega D\sqrt y$, and
\begin{equation}
K(z,\alpha)=\int_0^{\alpha}\sec\varphi\,J_1(z\sec\varphi)\,d\varphi .
\label{eq:K}
\end{equation} For $M$-PSK, with $z=\omega\sin(\pi/M)\sqrt{y}$,
\begin{equation}
g_{\mathrm s}=-\frac{e^{-\omega^2/4}}{\pi\omega}\Big[\sin z+z\,K\Big(z,\frac\pi2-\frac\pi M\Big)\Big],
\label{eq:mpsk}
\end{equation}
and for square $M$-QAM, with $z=\omega d\sqrt{y}$,
\begin{multline}
g_{\mathrm s}=-\frac{4(\sqrt M-1)e^{-\omega^2/4}}{\pi M\omega}\\
\times\Big[\sin z+(\sqrt M-1)z\,K\Big(z,\frac\pi4\Big)\Big].
\label{eq:qamser}
\end{multline}
\end{enumerate}
The average BER and SER are the means of \eqref{eq:cond} and \eqref{eq:ser} over the density $f_0$ of \eqref{eq:gamma}, without ordering.
\end{theorem}

\begin{proof}
(a) Given $y$, $C(\omega;y)=e^{-\omega^2/4}\Phi(\omega;y)$ by Proposition~\ref{prop:ogcf}, and Lemma~\ref{lem:gate}(a) with $b=D_i\sqrt y$ gives each erfc term of \eqref{eq:ber}; the terms share $C$, differ only through $D_i$, and add up with the weights $A_i$, with $\sum_iA_i=\tfrac12$.
(b) Given $y$ and $s_0$, an error occurs when $\tilde I+W$ of \eqref{eq:dist} leaves the decision region of $s_0$. Since $\tilde I+W$ is circularly symmetric (P3), Craig's method \cite[Sec.~4.1.1]{SimonAlouini2005} holds with its tail \eqref{eq:lemb}, $C=e^{-\omega^2/4}\Phi$, in place of the Gaussian one: a piece at distance $D$, seen over $(0,\alpha)$, adds the mean over $\varphi$ of the tail at $D\sqrt y\sec\varphi$. With $z=\omega D\sqrt y$ and the angle integral inside ($\sec\varphi\le\sec\alpha$, $|J_1|\le1$),
\begin{multline}
\frac1{2\pi}\int_0^{\alpha}\Prob\Big\{|\tilde I+W|>\frac{D\sqrt y}{\cos\varphi}\Big\}\,d\varphi=\frac{\alpha}{2\pi}\\
-\frac1{2\pi}\int_0^\infty e^{-\omega^2/4}\,\Phi(\omega;y)\,z\,K(z,\alpha)\,\frac{d\omega}{\omega}.
\label{eq:piece}
\end{multline}
A half-line has $\alpha=\pi/2$ and $zK(z,\pi/2)=\sin z$ \cite[eq.~(10.22.48)]{NIST2010}, as Lemma~\ref{lem:gate}(a) also gives. An $M$-PSK point has two half-lines and two segments with $\alpha=\pi/2-\pi/M$ at $D=\sin(\pi/M)$; square QAM has $8(L-1)$ half-lines and $8(L-1)^2$ segments with $\alpha=\pi/4$ over its $M$ points, at distance $d$. Adding \eqref{eq:piece} over the pieces and taking the mean over the points, with the constants of mean $(M-1)/M$, gives \eqref{eq:ser}--\eqref{eq:qamser}.
\end{proof}

Both integrals converge absolutely: see Appendix~\ref{app:master} for \eqref{eq:cond}; in \eqref{eq:ser}, $|zK(z,\alpha)|\le z\alpha\sec\alpha$ for $\alpha<\pi/2$, and $zK(z,\pi/2)=\sin z$. For $M$-PSK and square $M$-QAM, \eqref{eq:mpsk} and \eqref{eq:qamser} are \cite[eqs.~(8.22), (8.12)]{SimonAlouini2005} with the exact tail \eqref{eq:lemb} in place of the Gaussian one; only circular symmetry is used, so for QAM the in-phase and quadrature parts of the disturbance may be dependent.

\subsection{Error Rates of a SIC Stage}\label{sec:stage}

Theorem~\ref{thm:master} averages over the stage at which user $0$ is decoded. User $0$ is at stage $k$ when a set $\mathcal S$ of exactly $k-1$ other users is stronger and the rest are weaker. Expanding the product \eqref{eq:Phi} of $\Phi_l=\Phi_l^{\mathrm s}+\Phi_l^{\mathrm w}$ gives one term for each set $\mathcal S$, and the terms with $|\mathcal S|=k-1$ belong to stage $k$.

\begin{proposition}[SIC stage $k$]\label{prop:stage}
Let
\begin{equation}
\Phi^{(k)}(\omega;y)=\sum_{|\mathcal S|=k-1}\;\prod_{l\in\mathcal S}\Phi_l^{\mathrm s}(\omega;y)\prod_{l\in\bar{\mathcal S}}\Phi_l^{\mathrm w}(\omega;y),
\label{eq:stagegen}
\end{equation}
where $\mathcal S$ runs over the sets of $k-1$ users other than user $0$, and $\bar{\mathcal S}$ is the set of the other users not in $\mathcal S$. Then $q_k(y)=\Phi^{(k)}(0;y)$ is the probability that user $0$, with power $y$, is decoded at stage $k$, and, given $y$ and stage $k$, its BER $P_b(y\,|\,k)$ and SER $P_{\mathrm s}(y\,|\,k)$ are \eqref{eq:cond} and \eqref{eq:ser} with $\Phi$ replaced by $\Phi^{(k)}/q_k$. Then $P_b(y)=\sum_{k=1}^Nq_k(y)P_b(y\,|\,k)$, and similarly for the SER.
\end{proposition}

\begin{proof}
Given $y$, the other users are independent (P2). For a fixed set $\mathcal S$, the steps of the proof of Proposition~\ref{prop:ogcf}, with user $l$ kept stronger for $l\in\mathcal S$ and weaker for $l\in\bar{\mathcal S}$, give the CHF of the disturbance on this event times its probability, $e^{-\omega^2/4}\prod_{l\in\mathcal S}\Phi_l^{\mathrm s}\prod_{l\in\bar{\mathcal S}}\Phi_l^{\mathrm w}$. The sum over the sets with $|\mathcal S|=k-1$ gives $e^{-\omega^2/4}\Phi^{(k)}(\omega;y)$ for stage $k$. Since $\Phi_l^{\mathrm s}(0;y)=\bar F_l(y)$ and $\Phi_l^{\mathrm w}(0;y)=F_l(y)$, $\Phi^{(k)}(0;y)=q_k(y)$, so $\Phi^{(k)}/q_k$ is the CHF given $y$ and stage $k$, and Lemma~\ref{lem:gate} gives these error rates, with the constants of \eqref{eq:cond} and \eqref{eq:ser}. Last, $\Phi_l^{\mathrm s}+\Phi_l^{\mathrm w}=\Phi_l$ gives $\sum_k\Phi^{(k)}=\Phi$, so $\sum_kq_k=1$, and the sum over $k$ of $q_k(y)P_b(y\,|\,k)$ is \eqref{eq:cond}.
\end{proof}

By \eqref{eq:stagegen}, $\Phi^{(k)}$ is the coefficient of $\xi^{k-1}$ in $\prod_{l\neq0}(\Phi_l^{\mathrm w}+\xi\,\Phi_l^{\mathrm s})$, so all stages follow in $N-1$ steps by multiplying in one user at a time.

Given stage $k$, the power of user $0$ has the density
\begin{equation}
f_0(y\,|\,k)=\frac{f_0(y)\,q_k(y)}{\bar q_k},
\label{eq:fcond}
\end{equation}
where $\bar q_k=\int_0^\infty f_0(y)\,q_k(y)\,dy$ is the probability of stage $k$; for $N$ independent and identically distributed (i.i.d.) users, $\bar q_k=1/N$ and $f_0(y\,|\,k)$ is the density of the $k$-th largest power. The BER of user $0$ at stage $k$, $P_b^{(k)}$, is the mean of $P_b(y\,|\,k)$ over $f_0(y\,|\,k)$, and similarly for the SER; these are the curves with correct decisions in Section~\ref{sec:results}. The BER of stage $k$, whichever user is decoded there, is $\bar P_b^{(k)}=\sum_i\bar q_{k,i}P_{b,i}^{(k)}$, where user $i$ is taken as user $0$ and $\sum_i\bar q_{k,i}=1$, and $\bar P_{\mathrm s}^{(k)}$ is the same for the SER; for i.i.d.\ users $\bar P_b^{(k)}=P_b^{(k)}$.
\section{Imperfect SIC}\label{sec:imperfect}

SIC is imperfect for the two reasons of Section~\ref{sec:tagged}. Imperfect CSI keeps the product form of Proposition~\ref{prop:ogcf}, with one more factor per user (P4; Section~\ref{sec:esterr}). Error propagation breaks it, since the residual of a wrong decision depends on the noise and interference of the earlier stage, which the next stage also sees \cite{AlDweik2024BER,PrasadVaranasi2004}. For BPSK, stages~1 and~2 still see one planar disturbance, which gives the exact BER of stage~2, and the later stages are bounded (Section~\ref{sec:errprop}); for QPSK and QAM, which need four real dimensions already at stage~2 when $N_{\mathrm r}\ge2$, the bound uses the error rates with correct decisions.

\subsection{Imperfect CSI}\label{sec:esterr}

With imperfect CSI, $\nu=1+\sum_l\sigma_l^2c_l^2$ in \eqref{eq:dist} is random, and in $C$ of Lemma~\ref{lem:gate} it enters the exponent. Each user adds the factor $e^{-\omega^2\sigma_l^2c_l^2/4}$ of its estimation error, whether it is weaker or canceled (P4), so the dependence between the numerator and the denominator of \eqref{eq:margin} is kept exactly. Since $\nu$ contains $\sigma_0^2c_0^2$, the disturbance now depends on the level of user $0$, so \eqref{eq:ber} is used for each level. A level of amplitude $c$ has the weights $A_i(c)=(n_i^{+}-n_i^{-})/(2\log_2L)$, where $n_i^{+}$ ($n_i^{-}$) is the number of decision boundaries at distance $D_i\sqrt{X_0}$ from this level at which a bit leaves (returns to) its transmitted value. This is the per-level form of the counting in \cite[Sec.~II-B]{ChoYoon2002}; the mean over the levels is $A_i$ of \eqref{eq:ber}. The levels $\pm c$ have the same weights, since the binary reflected Gray code of \cite{ChoYoon2002} gives $-c$ the label of $c$ with the first bit complemented. For 4-PAM \cite[Fig.~1]{ChoYoon2002}, the level $3d$ has $(A_0,A_1,A_2)=(\tfrac14,\tfrac14,-\tfrac14)$ and the level $d$ has $(\tfrac12,\tfrac14,0)$; their mean is the 16-QAM weights of Section~\ref{sec:ber}.

\begin{proposition}[Imperfect CSI]\label{prop:est}
With imperfect CSI and correct decisions, Theorem~\ref{thm:master} and Proposition~\ref{prop:stage} hold with
\begin{equation}
\begin{aligned}
\Phi_l^{\mathrm s}(\omega;y)&=\bar F_l(y)\sum_mp_{l,m}\,e^{-\omega^2\sigma_l^2c_{l,m}^2/4},\\
\Phi_l^{\mathrm w}(\omega;y)&=\sum_mp_{l,m}\,e^{-\omega^2\sigma_l^2c_{l,m}^2/4}\,\psi_l(\omega c_{l,m};y)
\end{aligned}
\label{eq:Gest}
\end{equation}
in place of \eqref{eq:G}, and with the kernels
\begin{equation}
g_{\mathrm b}(\omega;y)=\E\Big[e^{-\omega^2\sigma_0^2c_0^2/4}\sum_iA_i(c_{0,\mathrm I})\sin\big(\omega D_i\sqrt y\big)\Big],
\label{eq:gbest}
\end{equation}
and $g_{\mathrm s}$ of \eqref{eq:gs} with $e^{-\omega^2\sigma_0^2c_0^2/4}$ inside the mean, where the means are over the amplitudes of user $0$ (Section~\ref{sec:rings}), with $c_{0,\mathrm I}=c_0$ for PAM.
\end{proposition}

\begin{proof}
Given $y$ and the amplitudes of user $0$, the steps of the proof of Proposition~\ref{prop:ogcf}, with the factor $e^{-\omega^2\sigma_l^2c_l^2/4}$ of each user and $e^{-\omega^2(1+\sigma_0^2c_0^2)/4}$ for user $0$, give $C(\omega;y)=e^{-\omega^2(1+\sigma_0^2c_0^2)/4}\Phi(\omega;y)$ with \eqref{eq:Gest}. Lemma~\ref{lem:gate} then gives each erfc and circle term as in the proof of Theorem~\ref{thm:master}, with the weights $A_i(c_{0,\mathrm I})$ and the pieces of $s_0$. The factors and the weights of user $0$ belong to user $0$ alone, and $\Phi$ does not depend on them, so their mean is taken in the kernels; the constants $\sum_iA_i(c)$ have the mean $\tfrac12$.
\end{proof}

For PSK, the kernels are those of Section~\ref{sec:framework} times $e^{-\omega^2\sigma_0^2/4}$. When all users send PSK, $\bm w+\sum_l\bm\epsilon_ls_l$ is white Gaussian with power $\nu=1+\sum_l\sigma_l^2$ per antenna, independent of the estimates and symbols (P4), and SIC uses only the estimates; so the system is exactly equivalent to one with perfect CSI and the mean powers $\rhob_l/\nu$, at every stage, with correct decisions and with error propagation.

\subsection{Error Propagation}\label{sec:errprop}

\begin{lemma}[Planar disturbance]\label{lem:iso}
Let $\mathcal W$ be a set of users weaker than user $0$, and let $\bm V=\sum_{l\in\mathcal W}\hat{\bm h}_ls_l+\bm w+\sum_{l}\bm\epsilon_ls_l$ collect their signals, the noise and the estimation errors of all users. Given $X_0=y$, the amplitudes $c_l$ of the users not in $\mathcal W$, and the event that the users of $\mathcal W$ are weaker, let $\bm u_0$ and $\bm u_1$ be unit vectors independent of $\bm V$, with $\operatorname{Re}\{\bm u_1^{\mathsf H}\bm u_0\}=\gamma$. Then, given $\bm u_0$ and $\bm u_1$, $\zeta=\bm u_0^{\mathsf H}\bm V$ is circularly symmetric, its in-phase part has the CHF
\begin{equation}
C_{\mathcal W}(\omega;y)=e^{-\frac{\omega^2}{4}\big(1+\sum_{l\notin\mathcal W}\sigma_l^2c_l^2\big)}\prod_{l\in\mathcal W}\frac{\Phi_l^{\mathrm w}(\omega;y)}{F_l(y)},
\label{eq:CW}
\end{equation}
with $\Phi_l^{\mathrm w}$ of \eqref{eq:Gest},
and $v_1=\operatorname{Re}\{\bm u_1^{\mathsf H}\bm V\}$ and $v_0=\operatorname{Re}\{\bm u_0^{\mathsf H}\bm V\}$ have the joint distribution of $\operatorname{Re}\{e^{j\arccos\gamma}\zeta\}$ and $\operatorname{Re}\{\zeta\}$.
\end{lemma}

\begin{proof}
For a vector $\bm g$ independent of $\bm V$, as in the proof of Proposition~\ref{prop:ogcf}, a rotation that takes $\bm g$ to $\|\bm g\|$ times the first unit vector does not change the distributions of the $\bm u_l$ and of the Gaussian part \cite[App.~A]{TseViswanath2005}. So $\E[e^{j\operatorname{Re}\{\bm g^{\mathsf H}\bm V\}}\,|\,\bm g]=C_{\mathcal W}(\|\bm g\|;y)$: with $\omega=\|\bm g\|$, a user of $\mathcal W$ gives the factor $\Phi_l^{\mathrm w}(\omega;y)/F_l(y)$, by \eqref{eq:calJ} and the proof of Proposition~\ref{prop:ogcf}, with the same amplitude in its signal and its error; the noise and the errors of the other users give the exponent (P4), and the users are independent (P2). With $\bm g=\omega e^{j\beta}\bm u_0$ this is the CHF of $\operatorname{Re}\{e^{-j\beta}\zeta\}$ for every $\beta$, and with $\bm g=\omega_1\bm u_1+\omega_0\bm u_0$, $\|\bm g\|=|\omega_1e^{j\arccos\gamma}+\omega_0|$, it is the joint CHF of $(v_1,v_0)$ and of $(\operatorname{Re}\{e^{j\arccos\gamma}\zeta\},\operatorname{Re}\{\zeta\})$.
\end{proof}

\begin{figure}[t]
\centering
\includegraphics{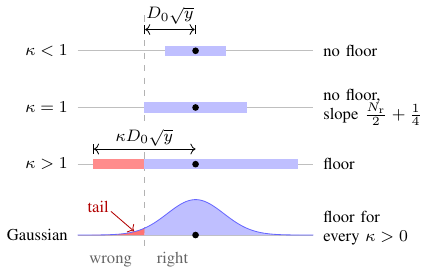}\space\space
\caption{Normalized peak interference $\kappa$ of \eqref{eq:kappa}, BPSK without noise. Dot: the signal $D_0\sqrt y$ ($D_0=1$ for BPSK); bar: the values of $D_0\sqrt y+I$ that the weaker users allow; dashed: the decision boundary. All lengths scale with $\sqrt y$, and a part beyond the boundary (red) gives a floor; slope: Proposition~\ref{prop:slope}. Last row: the Gaussian model, whose tail crosses the boundary for every $\kappa>0$.}
\label{fig:kappa}
\end{figure}

\begin{figure}[t]
\centering
\includegraphics{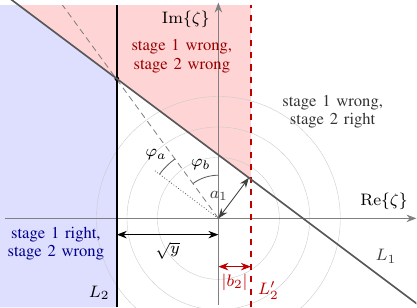}\space\space
\caption{Error events of stages 1 and 2 in the plane of $\zeta$ (Lemma~\ref{lem:iso}), given $x$, $y$ and $\gamma<0$ (Proposition~\ref{prop:ep}). A wrong decision at stage 1 (beyond $L_1$) moves the boundary of stage 2 from $L_2$ to $L_2'$. Shaded: the two terms of \eqref{eq:ep}, $H(\sqrt y)-G(a_1,\sqrt y)$ (blue) and $G(a_1,b_2)$ (red); here $b_2<0$, so stage 2 is then wrong even without noise. $\varphi_a$, $\varphi_b$ of \eqref{eq:Gab}: angles between the ray to the vertex of the wedge (dot) and the direction of $L_1$ (dotted) and $L_2$.}
\label{fig:regions}
\end{figure}

\begin{proposition}[Stage 2 with error propagation, BPSK]\label{prop:ep}
Let all users send BPSK, and let user~$0$, with power $y$, be decoded at stage~2, after user~$1$, with power $x>y$. Given $x$, $y$ and $\gamma=s_0s_1\sqrt{B_1}\cos\theta_1$, the BER of user~$0$ with error propagation is
\begin{multline}
\tilde P_b(x,y,\gamma)=H\big(\sqrt y\big)-G\big(a_1,\sqrt y\big)\\
+G\big(a_1,b_2\big),\quad \begin{aligned}a_1&=\sqrt x+\gamma\sqrt y,\\ b_2&=\sqrt y+2\gamma\sqrt x,\end{aligned}
\label{eq:ep}
\end{multline}
where $H(b)=\Prob\{v_0<-b\}$ and $G(a,b)=\Prob\{v_1<-a,\,v_0<-b\}$, for $(v_1,v_0)$ of Lemma~\ref{lem:iso} with $\mathcal W$ the other users, are, for $a>0$ ($b\ge0$ in $H$),
\begin{align}
H(b)&=\frac1\pi\int_0^{\pi/2}\bar F_\zeta\Big(\frac b{\sin\varphi}\Big)\,d\varphi,\nonumber\\
G(a,b)&=\frac1{2\pi}\int_0^{\varphi_a}\bar F_\zeta\Big(\frac a{\sin\varphi}\Big)\,d\varphi\nonumber\\
&\quad+\frac{\operatorname{sgn}(b)}{2\pi}\int_0^{\varphi_b}\bar F_\zeta\Big(\frac{|b|}{\sin\varphi}\Big)\,d\varphi,
\label{eq:Gab}
\end{align}
with $\bar F_\zeta(r)=\Prob\{|\zeta|>r\}$, \eqref{eq:lemb} with $C_{\mathcal W}$ in place of $C$, $\varphi_a=\operatorname{atan2}\big(a\sqrt{1-\gamma^2},\,b-\gamma a\big)$ and $\varphi_b=\operatorname{atan2}\big(|b|\sqrt{1-\gamma^2},\,a-\gamma b\big)$. Given $y$ and stage~2, the BER of user~$0$ is
\begin{multline}
\tilde P_b(y\,|\,2)=\frac1{q_2(y)}\sum_{n\neq0}\prod_{l\neq0,n}F_l(y)\\
\times\int_y^\infty f_n(x)\,\E_\gamma\big[\tilde P_b(x,y,\gamma)\big]\,dx,
\label{eq:epcond}
\end{multline}
where user $n$ takes the role of user~$1$, and $\gamma$ has the density $\frac{\Gamma(N_{\mathrm r})}{\sqrt\pi\,\Gamma(N_{\mathrm r}-1/2)}(1-\gamma^2)^{N_{\mathrm r}-3/2}$ on $(-1,1)$.
\end{proposition}

\begin{proof}
With $\bm u_l$ of the proof of Proposition~\ref{prop:ogcf}, $\operatorname{Re}\{\bm u_1^{\mathsf H}\bm u_0\}=\sqrt{B_1}\cos\theta_1$ by \eqref{eq:B}. Since $|s_l|=1$ and the errors are circular (P4), $\bm V$ is independent of $\bm u_0,\bm u_1,s_0,s_1$, so, by Lemma~\ref{lem:iso}, we take $s_1=s_0=1$ and $\operatorname{Re}\{\bm u_1^{\mathsf H}\bm u_0\}=\gamma$. Stage~1 decides on $\sqrt x+\gamma\sqrt y+v_1$ and errs when $v_1<-a_1$ ($a_1>0$ since $x>y$). Stage~2 decides on $\sqrt y+v_0$ if stage~1 is right, and on $\sqrt y+2\gamma\sqrt x+v_0$ if it is wrong, since the residual $2\sqrt x\,\bm u_1$ adds $2\gamma\sqrt x$; the two cases, the shaded regions of Fig.~\ref{fig:regions}, give \eqref{eq:ep}. By Lemmas~\ref{lem:iso} and~\ref{lem:gate}(b), $\zeta$ is circularly symmetric with the tail $\bar F_\zeta$. So $H$ and $G$, the probabilities of a half-plane and of the wedge of Fig.~\ref{fig:regions}, are Craig's forms \cite[eqs.~(4.2), (4.6), (4.17)]{SimonAlouini2005} with $\bar F_\zeta$ in place of the Gaussian tail: the ray through the vertex splits the wedge into two pieces, seen from the origin over $\varphi_a$ and $\varphi_b$ (Fig.~\ref{fig:regions}), the upper limits of \cite[eq.~(4.17)]{SimonAlouini2005} with $\rho=\gamma$. For $b<0$, the case drawn in Fig.~\ref{fig:regions}, the wedge is the first piece less the second, which gives \eqref{eq:Gab}. In \eqref{eq:epcond}, $f_n(x)\prod_{l\neq0,n}F_l(y)$ on $x>y$ is the density of the power of the one stronger user $n$, with total $q_2(y)$ over $n$. By P1, $\gamma$ is independent of the powers and, like $\sqrt{B_1}\cos\theta_1$, is one real coordinate of a point uniform on the unit sphere of $\mathbb R^{2N_{\mathrm r}}$, with the density given.
\end{proof}

The BER of user $0$ at stage~2 with error propagation, $\tilde P_b^{(2)}$, is the mean of \eqref{eq:epcond} over $f_0(y\,|\,2)$. In \eqref{eq:ep} the first term gives the BER with correct decisions, $P_b(y\,|\,2)$ of Proposition~\ref{prop:stage} (Proposition~\ref{prop:est} with imperfect CSI), and the other two are the exact effect of error propagation.

\begin{proposition}[Two-sided bounds for later stages]\label{prop:prop}
For $k\ge3$, let $\tilde{\bar P}_b^{(k)}$ be the BER of stage $k$ with error propagation, $\bar P_b^{(k|k-1)}$ that of a receiver that cancels the true symbols at the stages before $k-1$ and its own decision at stage $k-1$, and $\bar P_b^{(k)}$ and $\bar P_{\mathrm s}^{(i)}$ the BER of stage $k$ and the SER of stage $i$ with correct decisions. Then
\begin{equation}
\bar P_b^{(k|k-1)}-\delta_k\le\tilde{\bar P}_b^{(k)}\le\bar P_b^{(k|k-1)}+\delta_k,
\label{eq:twoside}
\end{equation}
where $\delta_k=\sum_{i=1}^{k-2}\bar P_{\mathrm s}^{(i)}$. For BPSK, given $y$ and stage $k$, the BER $P_b^{(k|k-1)}(y\,|\,k)$ of user~$0$ for this receiver is \eqref{eq:epcond} with $q_k$ in place of $q_2$ and without $\prod_{l\neq0,n}F_l(y)$, and with $\bar F_\zeta(r)$ in \eqref{eq:Gab} replaced by $\Phi^{(k|k-1)}(0;x,y)-\int_0^\infty rJ_1(\omega r)\,e^{-\omega^2\nu/4}\,\Phi^{(k|k-1)}(\omega;x,y)\,d\omega$, with $\nu=1+\sum_l\sigma_l^2$, where
\begin{equation}
\Phi^{(k|k-1)}(\omega;x,y)=\sum_{\mathcal S}\prod_{l\in\mathcal S}\bar F_l(x)\prod_{l\in\bar{\mathcal S}}\psi_l(\omega;y),
\label{eq:Psi}
\end{equation}
$\mathcal S$ runs over the sets of $k-2$ users other than $0$ and $n$, stronger than user $n$, and $\bar{\mathcal S}$ holds the rest, weaker than user $0$.
\end{proposition}

\begin{proof}
The order does not depend on the decisions, and up to its first wrong decision the practical receiver cancels the true symbols. So at stage $k$ it decides as the receiver of $\bar P_b^{(k|k-1)}$ unless a stage $i\le k-2$ errs with correct decisions, an event of probability at most $\delta_k$ by the union bound; this gives \eqref{eq:twoside}. For BPSK, stages $k-1$ and $k$ have the error events of Fig.~\ref{fig:regions}; a user stronger than user $n$ has probability $\bar F_l(x)$; $H$ and $G$ are linear in $\bar F_\zeta$, so the sum over these cases is taken on the CHF, which gives $\Phi^{(k|k-1)}$.
\end{proof}

The bounds \eqref{eq:twoside} are close when the stages before $k-1$ are reliable, so that $\delta_k$ is small. In $\delta_k$, $\bar P_{\mathrm s}^{(i)}$ follows from Proposition~\ref{prop:stage} with the SER of Theorem~\ref{thm:master}(b) for PSK and QAM, and, for $M$-PAM, with one erfc term of weight $1-1/M$ at distance $D_0$ (for $M>2$ with imperfect CSI, an inner level has weight $1$ and an outer level $\tfrac12$). For any modulation and $k\ge2$, the receiver that cancels the true symbols at all stages before $k$ gives $|\tilde{\bar P}_b^{(k)}-\bar P_b^{(k)}|\le\sum_{i=1}^{k-1}\bar P_{\mathrm s}^{(i)}$, which needs only Proposition~\ref{prop:stage}.
\section{High-SNR Behavior}\label{sec:highsnr}

The mean powers grow together, $\rhob_l=\varrho_lP$, with fixed $\varrho_l$ and the SNR $P\to\infty$, and the \emph{slope}, or diversity order, of an error rate $P_e$ is $\lim_{P\to\infty}(-\log P_e/\log P)$. In fading, an error at high SNR needs a variable to be near zero: a channel power, or the square of a margin. If its density near zero is of order $x^{d-1}$, the average error rate has the slope $d$, and the error rate given this variable sets the constant \cite[Prop.~1]{WangGiannakis2003}, \cite[Ths.~3, 4, eq.~(6)]{ZhangTepedelenlioglu2012}. With SIC, such an error depends on the peak of the interference: without noise, the decision is always correct when the largest possible interference is below the decision distance. This is the open eye of intersymbol interference \cite{Lucky1965} and of multiuser detection with fixed channel gains \cite[Ch.~3]{Verdu1998}.

With imperfect CSI, $\rhob_l/P\to\varrho_l$ and the variances $\sigma_l^2$ of the estimation errors stay bounded and converge (so $\nu$ converges); then Propositions~\ref{prop:floor} and~\ref{prop:slope} hold by the same steps (Section~\ref{sec:esterr}, Appendix~\ref{app:slope}), and the floors are those of perfect CSI.

\subsection{Normalized Peak Interference and Error Floor}\label{sec:kappa}

With fading, the interference has no fixed peak in general, but dynamic ordering gives one for every channel realization: a weaker user has $X_l<y$, and $B_l\le1$ in \eqref{eq:dist}, so each term of the interference $I$ of \eqref{eq:margin} is at most $c_l\sqrt y$ in magnitude, and
\begin{equation}
|I|\le\kappa D_0\sqrt y,\qquad \kappa=\frac1{D_0}\sum_{\text{weaker }l}c_{\max,l},
\label{eq:kappa}
\end{equation}
where $c_{\max,l}$ is the largest amplitude $c_l$ of user $l$ (Section~\ref{sec:rings}). We call $\kappa$ the \emph{normalized peak interference} (Fig.~\ref{fig:kappa}). For stage $k$, $\kappa$ is the largest value over the sets of $N-k$ weaker users. So $\kappa$ depends only on the constellations, not on the mean powers, the estimation errors or the number of antennas. A constellation of unit energy has $c_{\max,l}\ge1\ge D_0$, so $\kappa\ge N-k$: the last stage has $\kappa=0$, a BPSK user with one weaker PSK user has $\kappa=1$, and all other cases have $\kappa>1$. For the SER of $M$-PSK, $D_0=\sin(\pi/M)$, so one weaker PSK user gives $\kappa=1/\sin(\pi/M)>1$ for $M\ge4$. Apart from the last stage, $\kappa<1$ needs a power control that keeps each weaker received amplitude below a fixed fraction of the decoded one, as in \cite{Zhang2026}, where the transmit power follows the decoding order; \eqref{eq:kappa} then includes the power ratios. With $\kappa<1$, the noise must cross a boundary at a distance between $(1-\kappa)D_0\sqrt y$ and $(1+\kappa)D_0\sqrt y$, so $P_b(y\,|\,k)$ lies between two erfc terms, with no floor.

\begin{proposition}[Error floor]\label{prop:floor}
With correct decisions, let user $0$, of power $y=\bar yP$ with fixed $\bar y>0$, be at stage $k$. As $P\to\infty$, its BER tends to the BER without noise, which does not depend on $P$.
\begin{enumerate}
\item[(a)] If $\kappa\le1$, this limit is zero. At the last stage, $\kappa=0$, and the BER of user $0$ at stage $N$ and the BER of stage $N$ fall with slope $N_{\mathrm r}$.
\item[(b)] If $\kappa>1$, the limit is positive, so the BER of user $0$ at stage $k$ has a floor, the mean of the BER without noise over $f_0(y\,|\,k)$, and so does the BER of stage $k$.
\end{enumerate}
\end{proposition}

\begin{proof}
\emph{Limit.} Given $y=\bar yP$ and $k$, the ratios $X_l/P$, the fractions, the phases and the symbols have distributions that do not depend on $P$, so $I/\sqrt P$ has a fixed distribution, $I=D_i\sqrt y$ has probability zero, and $\Lambda_i=\sqrt P\,(D_i\sqrt{\bar y}-I/\sqrt P)/\sqrt\nu$. So $\operatorname{erfc}(\Lambda_i)\le2$ tends to $2\,\mathrm u(I-D_i\sqrt y)$, and, by bounded convergence, \eqref{eq:ber} tends to $2\sum_iA_i\Prob\{I>D_i\sqrt y\,|\,y,k\}$, the BER without noise.
(a) For $\kappa\le1$, $|I|\le D_0\sqrt y\le D_i\sqrt y$ by \eqref{eq:kappa}, with equality with probability zero, so the limit is zero. At stage $N$ there is no interference, so $P_b(y\,|\,N)$ is the BER of a single link, and $f_0(y\,|\,N)$ of \eqref{eq:fcond} is of order $y^{N_{\mathrm r}-1}$ near zero, which gives the slope $N_{\mathrm r}$ \cite[Prop.~1]{WangGiannakis2003}.
(b) $I$ exceeds $D_0\sqrt y$ with a positive probability (weaker powers close to $y$, $B_l$ close to $1$, aligned phases, the largest symbols), and every level has a boundary at distance $D_0\sqrt y$ on at least one side, which $I$ then crosses with the same probability by symmetry. So the decision is a wrong level with positive probability, and a wrong level has at least one wrong bit, so the limit is positive, although some weights $A_i$ are negative. Since $Pf_0(\bar yP)$, $q_k(\bar yP)$ and $\bar q_k$ do not depend on $P$, bounded convergence in \eqref{eq:fcond} gives the floors at stage $k$. The SER of Theorem~\ref{thm:master}(b) follows in the same way, with $|\tilde I|$ in place of $I$.
\end{proof}

Given $y=\bar yP$ and stage $k$, the CHF of $I/\sqrt P$ in this proof is $\Phi^{(k)}(\omega/\sqrt P;\bar yP)/q_k(\bar yP)$, free of $P$ by \eqref{eq:G} and \eqref{eq:cor}. So the OGCFs at the scaled frequency give the floor and, for $\kappa=1$, the density of the margin near zero, which sets the slope (Appendix~\ref{app:slope}).

\emph{Floors with error propagation.} As $P\to\infty$, with bounded $\sigma_l^2$, the BER of every stage with error propagation, also given the power $y=\bar yP$ of a user and its stage, tends to its BER without noise and estimation errors, which does not depend on $P$. Dividing the received vector and the estimates by $\sqrt P$ does not change the decisions; the scaled noise and errors tend to zero, each decision variable is on a boundary with probability zero, and, by induction over the stages, the decisions tend to those without noise. The floor of stage $k$ is zero when the decisions without noise are correct at all stages up to $k$, and it includes the errors passed on by an earlier stage with $\kappa>1$ (Section~\ref{sec:results}).

\emph{Floors and the mean-power gap.} With a fixed order, the floor falls as the power ratio or the number of antennas grows \cite{AlaaEldin2025}. Without noise, an error at stage~1 needs the channel of the near user, of the largest mean power, to fade to the level of the far users, so the gap between their mean powers plays the role of the SNR. Let the near user, user~1, have the mean power $\varrho_1P$, and each far user $n$ the mean power $\mu\varrho_nP$, $\mu>0$ (a gap when $\mu<1$), and let $\Pi(v)$ be the BER of stage~1 without noise given $X_1=vP$ when $\mu=1$; it does not depend on $P$. Its part with user~1 decoded is the limit of $q_1(vP)P_b(vP\,|\,1)$ of Proposition~\ref{prop:stage}; in the other part, a far user is decoded and user~1 interferes.

\begin{proposition}[Floor and mean-power gap]\label{prop:gap}
With correct decisions, the floor of stage~1 (Proposition~\ref{prop:floor}) is, for every $\mu>0$,
\begin{equation}
\begin{gathered}
P_{\mathrm f}=\frac{\mu^{N_{\mathrm r}}}{\Gamma(N_{\mathrm r})\varrho_1^{N_{\mathrm r}}}\int_0^\infty v^{N_{\mathrm r}-1}e^{-\mu v/\varrho_1}\,\Pi(v)\,dv,\\
\Theta\mu^{N_{\mathrm r}}e^{-\mu\bar v/\varrho_1}\le P_{\mathrm f}\le\Theta\mu^{N_{\mathrm r}},
\end{gathered}
\label{eq:gap}
\end{equation}
where $\Theta=\int_0^\infty v^{N_{\mathrm r}-1}\Pi(v)\,dv/(\Gamma(N_{\mathrm r})\varrho_1^{N_{\mathrm r}})$ and, for $\Theta>0$, $\bar v$, the mean of $v$ under the weight $v^{N_{\mathrm r}-1}\Pi(v)$, do not depend on $\mu$. Here $\Theta>0$ unless $N=2$ and both users send BPSK, and then $P_{\mathrm f}=0$.
\end{proposition}

\begin{proof}
By Proposition~\ref{prop:floor}, $P_{\mathrm f}$ is the BER of stage~1 without noise. Without noise, the decisions do not change when all channels are scaled by one constant (\emph{Floors with error propagation}); scaling by $1/\sqrt\mu$ gives the far users the mean powers $\varrho_nP$, so, given $X_1=xP$, this BER is $\Pi(x/\mu)$. So $P_{\mathrm f}$ is the mean of $\Pi(X_1/(\mu P))$, the average error rate of a fading link with the SNR $1/\mu$ and the power gain $X_1/P$, of density $Pf_1(xP)$, free of $P$ by \eqref{eq:gamma}; with $x=\mu v$ this is \eqref{eq:gap}, of the form in \cite[Prop.~1]{WangGiannakis2003}, \cite[Th.~4]{ZhangTepedelenlioglu2012}. If user~1 is decoded first, an error needs $|I|>D_0\sqrt{vP}$, with $|I|\le\kappa D_0\max_n\sqrt{X_n}$ as in \eqref{eq:kappa}, for $\kappa$ of user~1 decoded; otherwise a far user has power above $vP$. So, with $\kappa_*=\max(1,\kappa)$, $\Pi(v)\le\sum_n\bar F_n(vP/\kappa_*^2)$, which falls exponentially in $v$, and all integrals are finite. With $t=\mu v/\varrho_1$, $e^{-t}\le1$ gives the upper bound, and Jensen's inequality for the convex $e^{-t}$, under the weight $v^{N_{\mathrm r}-1}\Pi(v)$, the lower one. Unless $N=2$ and both users send BPSK, $\kappa>1$ at stage~1 in at least one of the two cases, user~1 decoded or a far user decoded (Section~\ref{sec:kappa}), and both have positive probability given $X_1=vP$; so, as in the proof of Proposition~\ref{prop:floor}(b), $\Pi(v)>0$ and $\Theta>0$. For two BPSK users, $\kappa=1$ in both orders, so $\Pi=0$.
\end{proof}

So, as the gap grows, the floor falls as $\mu^{N_{\mathrm r}}$, like a BER of diversity order $N_{\mathrm r}$ with the SNR $1/\mu$. The upper bound $\Theta\mu^{N_{\mathrm r}}$, the high-SNR asymptote of \cite[Th.~4]{ZhangTepedelenlioglu2012} with $1/\mu$ in place of the SNR, bounds the floor for every gap, so it gives a safe gap for a target floor. The same steps hold for a fixed order, with $\Pi$ of that order, so the law $\mu^{N_{\mathrm r}}$ holds there too; dynamic ordering changes $\Theta$, and for two BPSK users it gives $P_{\mathrm f}=0$, where a fixed order has a floor.

\emph{Gaussian interference model.}\label{sec:gauss} The usual analyses treat the interference of the weaker users as Gaussian noise of the same power, given the powers \cite{PatelHoltzman1994,Haci2017} and, with MRC, the fractions $B_l$; this is exact only for Gaussian signaling. With the Gaussian CHF $e^{-\omega^2X_lB_l/4}$, the model replaces \eqref{eq:factor} by a gated moment generating function of the power \cite{Nam2014},
\begin{equation}
\Phi_l=\bar F_l(y)+\E\big[\mathrm u(y-X_l)\,e^{-\omega^2X_lB_l/4}\big],
\label{eq:KG}
\end{equation}
where the mean over $B_l$ given $X_l=x$ is ${}_1F_1(1;N_{\mathrm r};-\omega^2x/4)$ \cite[eq.~(13.4.1)]{NIST2010}. As $P\to\infty$, the SINR of this model tends to $y/\sum_{l\neq0}\mathrm u(y-X_l)X_lB_l$, whose distribution does not depend on $P$. So the model has a floor at every stage before the last, even for $\kappa\le1$: it lets the interference exceed its bound \eqref{eq:kappa}.

\subsection{Fractional Slope for \texorpdfstring{$\kappa=1$}{kappa = 1}}\label{sec:slope}

For $\kappa=1$ there is no floor (Proposition~\ref{prop:floor}(a)), but the interference can come arbitrarily close to the decision distance (equal powers, $B_l=1$, aligned phases), so the BER falls more slowly than without interference. Below, $\approx$ means that the ratio of the two sides tends to $1$ as $P\to\infty$.

\emph{Why a fractional slope.} The slope is the exponent, near zero, of the CDF of the square of the variable that must be small for an error: one real Gaussian variable gives $\tfrac12$, and $N_{\mathrm r}$ complex ones give $N_{\mathrm r}$. For $\kappa=1$ this variable is the margin $\sqrt y-Z$, where $Z=\sqrt{X_lB_l}\cos\vartheta_l$, the in-phase interference of the weaker user along the combining direction, is one of the $2N_{\mathrm r}$ real Gaussian parts of its channel, so the margin adds $\tfrac12$. The gate $X_l<y$ holds this channel in a ball of radius $\sqrt y$ in $\mathbb R^{2N_{\mathrm r}}$, so a margin below $t$ needs the cap of the ball beyond $Z=\sqrt y-t$, whose base, in the other $2N_{\mathrm r}-1$ real parts, has radius $\sqrt{t(2\sqrt y-t)}$, of order $P^{1/4}$, a fraction $P^{-1/4}$ of the spread of each part, so each of these parts adds only $\tfrac14$.

\begin{proposition}[Slope for $\kappa=1$]\label{prop:slope}
Let user $0$ use BPSK and the other users PSK, so that stage $N-1$ has $\kappa=1$, and let $\eta=N_{\mathrm r}/2+\tfrac14$. For every fixed $\bar y>0$, $P^{\eta}P_b(\bar yP\,|\,N-1)$ tends to a positive limit as $P\to\infty$, and so does $P^{\eta}$ times its mean over $f_0(y\,|\,N-1)$: the BER of user $0$ at stage $N-1$, given its power or not, falls with slope $\eta$. If all users use BPSK, the BER of stage $N-1$ does the same: $P^{\eta}\bar P_b^{(N-1)}\to \Upsilon_\eta$, with $\Upsilon_\eta>0$ given in Appendix~\ref{app:slope}. For one antenna and any number of users, with $U=\sum_n1/\rhob_n$ over all $N$ users,
\begin{equation}
\bar P_b^{(N-1)}\approx\frac{4^{3/4}\,\Gamma(\tfrac54)^2}{3\pi^{3/2}}\cdot\frac{U^2-\sum_n\rhob_n^{-2}}{U^{5/4}},
\label{eq:slope1}
\end{equation}
which, for $N$ users of equal mean power $\rhob$, is $(N-1)N^{-1/4}\rhob^{-3/4}$ times the first factor, so it grows with $N$. For two users, with mean powers $\rhob_0$ and $\rhob_1$, and $N_{\mathrm r}$ antennas,
\begin{multline}
\bar P_b^{(1)}\approx\frac{\Gamma(\tfrac32N_{\mathrm r}-\tfrac14)}{2\sqrt\pi\,\Gamma(N_{\mathrm r})\Gamma(\eta+1)}\\
\times\frac{(\rhob_0\rhob_1)^{N_{\mathrm r}/2-1/4}}{(\rhob_0+\rhob_1)^{3N_{\mathrm r}/2-1/4}} .
\label{eq:slope2}
\end{multline}
\end{proposition}

The proof is in Appendix~\ref{app:slope}; with imperfect CSI and PSK, \eqref{eq:slope1} and \eqref{eq:slope2} gain the factor $\nu^{\eta}$. Each antenna adds two real parts, and so only $\tfrac12$ to the slope, not $1$ as at the last stage. Proposition~\ref{prop:slope} gives the boundary case $\kappa=1$, where the asymptotic efficiency is zero \cite[Ch.~3]{Verdu1998} but the BER has no floor; we know of no earlier fractional slope for SIC in Rayleigh fading.

\subsection{Average BER of a User}\label{sec:useravg}

By Proposition~\ref{prop:stage} and Theorem~\ref{thm:master}, the average BER of user~$0$ is $P_b=\sum_k\int_0^\infty f_0(y)q_k(y)P_b(y\,|\,k)\,dy$, and $q_k(y)>0$ for every stage and every $y>0$, so every stage enters the average.

\begin{corollary}[Average BER of a user]\label{cor:user}\label{cor:prac2}
\begin{enumerate}
\item[(a)] If $\kappa>1$ at some stage of user $0$, its average BER $P_b$ has a positive floor, with correct decisions and with error propagation. For $N\ge3$ this is the case for every user, since stage~1 has $\kappa\ge N-1\ge2$.
\item[(b)] For two users, with user $0$ sending BPSK and the other user PSK, $P_b$ with correct decisions has no floor and falls with slope $\eta=N_{\mathrm r}/2+\tfrac14$, not $N_{\mathrm r}$.
\item[(c)] For two BPSK users, with perfect CSI or bounded $\sigma_l^2$, let $P_b^{(2)}$ and $\tilde P_b^{(2)}$ be the BER of user $0$ at stage~2 with correct decisions and with error propagation, and let $P_{b,1}^{(1)}$ be the BER of the other user at stage~1. For every SNR,
\begin{equation}
\tilde P_b^{(2)}\le P_b^{(2)}+P_{b,1}^{(1)},
\label{eq:pracbound}
\end{equation}
and the ratio of the two sides tends to $1$ as $P\to\infty$. So $\tilde P_b^{(2)}$, and $P_b$ with error propagation, fall with slope $\eta=N_{\mathrm r}/2+\tfrac14$ of stage~1, as with decision feedback \cite{PrasadVaranasi2004}, not with $N_{\mathrm r}$.
\end{enumerate}
\end{corollary}

\begin{proof}
(a) Each term of $P_b$ is nonnegative, and the term of that stage tends to a positive limit, as in the proof of Proposition~\ref{prop:floor}(b) with the weight $f_0(y)q_k(y)$. Stage~1 has the largest $\kappa$ and no earlier decision, so its term is the same with error propagation. (b) User $0$ is decoded first, with $\kappa=1$, or last, with $\kappa=0$. The term of stage~2 falls with slope $N_{\mathrm r}$ by Proposition~\ref{prop:floor}(a), and the term of stage~1 with slope $\eta$ by Proposition~\ref{prop:slope}. As $\eta<N_{\mathrm r}$, stage~1 sets the slope. (c) User $0$ is at stage~2 exactly when the other user is at stage~1, with probability $\bar q_2$. On this event, let $\mathcal E_1$ be an error at stage~1, $\mathcal E_2$ an error of user $0$ at stage~2 with correct decisions, and $\mathcal C_2$ a correct decision at stage~2 of the practical receiver. The practical receiver errs at stage~2 only if $\mathcal E_2$ or $\mathcal E_1$ occurs (proof of Proposition~\ref{prop:prop}), which gives \eqref{eq:pracbound}, and it errs on $\mathcal E_1$ unless $\mathcal C_2$ occurs, so $\tilde P_b^{(2)}\ge P_{b,1}^{(1)}-\Prob\{\mathcal E_1,\mathcal C_2\}/\bar q_2$. Given $x>y$ and $\gamma$, $v_1$ and $v_0$ are Gaussian with variance $\nu/2$, since $\mathcal W$ is empty. If $a_1\ge\sqrt x/4$, $\mathcal E_1$ needs $v_1<-\sqrt x/4$; otherwise $-\gamma>\tfrac34\sqrt{x/y}$, so $b_2<-\sqrt x/2$, and $\mathcal C_2$ needs $v_0>\sqrt x/2$. So $\Prob\{\mathcal E_1,\mathcal C_2\}\le\E[\operatorname{erfc}(\sqrt{X_1/(16\nu)})]$, at most of order $P^{-N_{\mathrm r}}$ \cite[Prop.~1]{WangGiannakis2003}. By Proposition~\ref{prop:slope} for the other user, $P_{b,1}^{(1)}$ falls with slope $\eta<N_{\mathrm r}$, and $P_b^{(2)}$ with slope $N_{\mathrm r}$ (Proposition~\ref{prop:floor}(a)), so the ratio of the two sides of \eqref{eq:pracbound} tends to $1$. Stage~1 has no earlier decision, so, with (b), $P_b$ with error propagation also falls with slope $\eta$.
\end{proof}

So a user does not have the diversity order of its last stage: its average BER is limited by the stages with weaker users.
\section{Numerical Results}\label{sec:results}\label{sec:num}

\begin{figure}[t]
\centering
\includegraphics{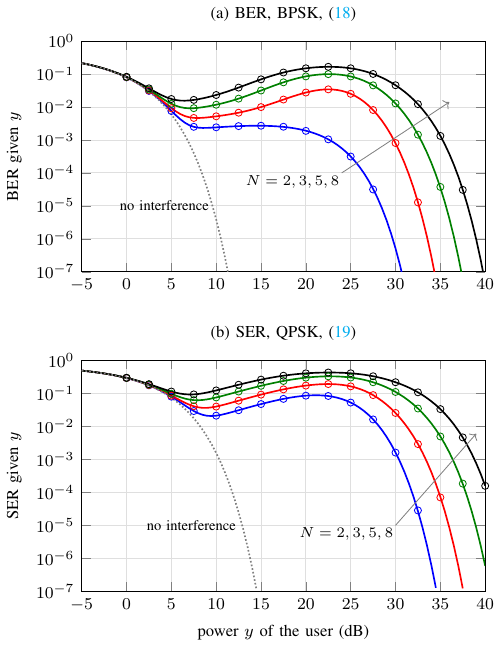}\space\space
\caption{Error rate of a user given its power $y$, $N$ users of mean SNR $20$~dB, $N_{\mathrm r}=1$.}
\label{fig:giveny}
\end{figure}

\begin{figure*}[t]
\centering
\includegraphics{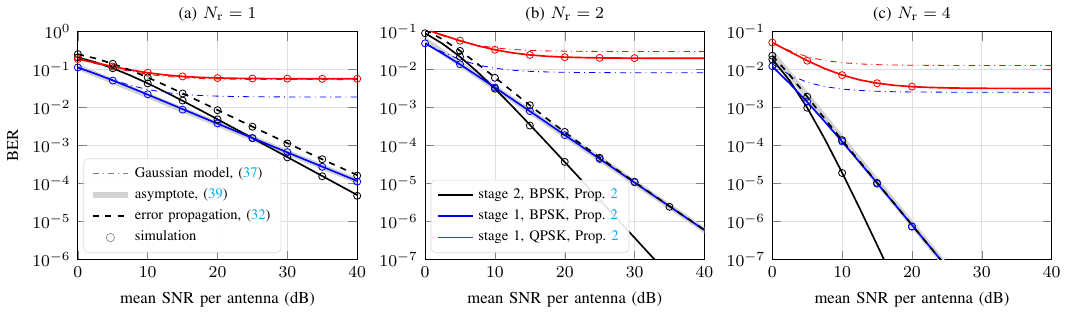}\space\space
\caption{BER of a user at stages~1 and~2, two users with equal mean powers; Gaussian model in the color of the exact curve.}
\label{fig:classes}
\end{figure*}

As in Section~\ref{sec:highsnr}, the SNR is $P$, the mean power per antenna over the noise. The lines are analysis, computed with Gauss--Legendre rules in $\omega$ and $y$ (doubling the nodes changes them by less than $10^{-5}$ relatively); the circles are Monte Carlo simulations of the two receivers of Section~\ref{sec:tagged}, each with at least 200 errors. Unless stated otherwise, the CSI is perfect.

\emph{Error rate given the power of the user.} Fig.~\ref{fig:giveny} plots the error rate of a user against its power $y$, \eqref{eq:cond} and \eqref{eq:ser}, for $N$ users with equal mean powers. For small $y$ the curves follow the curve without interference, since the other users are very likely stronger and canceled. As $y$ approaches the mean power of the others, the error rate rises although the signal grows. The $y$-derivative of the factor \eqref{eq:factor} of a PSK user $l$, $-[1-\mathcal J_{N_{\mathrm r}}(\omega\sqrt y)]f_l(y)$, shows why: $\Phi_l$ changes only when a user of power just equal to $y$ moves from stronger and canceled to weaker and interfering, with the largest amplitude that the order allows, $\sqrt y$, the decision distance of BPSK. The density $f_l(y)$ sets how often this happens. For small $y$, such a user is below the noise ($1-\mathcal J_{N_{\mathrm r}}$ is small); near the mean powers, $f_l(y)$ is not small, so strong interferers keep arriving and the error rate rises; well above them, $f_l(y)$ is negligible, the other users are weaker with powers far below $y$, and the error rate falls. The height of the rise follows $\kappa$ (Section~\ref{sec:kappa}): for BPSK with $N=2$, $\kappa=1$, the weaker user can reach but not cross the decision boundary, and the BER has an almost flat plateau; for $N\ge3$, $\kappa\ge2$, and the BER has a peak that grows with $N$; for QPSK, $\kappa=\sqrt2$, so the SER has a peak already for $N=2$. So a target error rate can be missed over this range of $y$.

\emph{Three types of high-SNR behavior.} Fig.~\ref{fig:classes} plots the BER of a user at stages~1 and~2, for BPSK and QPSK and $N_{\mathrm r}=1$, $2$ and~$4$. With correct decisions, the curves show three types: stage~2 falls with slope $N_{\mathrm r}$; stage~1 with BPSK falls more slowly, with no floor; and stage~1 with QPSK has a floor. The normalized peak interference $\kappa$ of \eqref{eq:kappa} explains them (Propositions~\ref{prop:floor} and~\ref{prop:slope}). The last stage has $\kappa=0$. Stage~1 with BPSK has $\kappa=1$ and the slope $\eta=N_{\mathrm r}/2+\tfrac14$; its curve approaches the asymptote \eqref{eq:slope2}, within 1\% above 30~dB in (a) and (b) and 5\% at the edge of (c), which checks $\Upsilon_\eta$. Stage~1 with QPSK has $\kappa=\sqrt2$, and, by Proposition~\ref{prop:floor}, its floor is the BER without noise. A bit is then wrong only if the interference along its axis, $Z$ of Appendix~\ref{app:slope}, exceeds $\sqrt{y/2}$; as the other user is weaker, this one real part of its channel then carries more power than its other $2N_{\mathrm r}-1$ real parts together. Each antenna adds two such parts, so more antennas lower the floor but do not remove it. Given $y$, by \eqref{eq:psiZ}, a wrong bit has the probability $\int_{\sqrt{y/2}}^{\sqrt y}f_Z(z)F_l^{\perp}(y-z^2)\,dz$, and its mean over the power, as in \eqref{eq:slopeexact}, gives the floors $0.058$, $0.020$ and $0.0032$ for $N_{\mathrm r}=1$, $2$ and~$4$, the levels of the curves at 40~dB. The SER floor is twice the BER floor, since $|\tilde I|^2<y$ does not let both bits be wrong together. So $\kappa$, set by the constellations alone, sets the type, and $N_{\mathrm r}$ only the slope or the level of the floor.

\emph{Error propagation.} The dashed lines of Fig.~\ref{fig:classes} are the BER at stage~2 of two BPSK users with error propagation (Proposition~\ref{prop:ep}). At high SNR they leave the curve of stage~2 with correct decisions and approach the sum of the stage-1 and stage-2 curves, the bound \eqref{eq:pracbound}, and the loss grows with the SNR and with $N_{\mathrm r}$. A wrong decision at stage~1 is most likely when the two signals nearly cancel, and its residual, twice the stronger signal, then decides stage~2 ($b_2<0$ in Fig.~\ref{fig:regions}). So, by Corollary~\ref{cor:user}(c), error propagation changes the slope of the last stage, not only its level.

\emph{Gaussian model.} The dash-dotted lines of Fig.~\ref{fig:classes} are the Gaussian model of stage~1 (Section~\ref{sec:gauss}). With BPSK it has a floor where the exact BER has none. With QPSK both have floors; the Gaussian floor is slightly below the exact one for one antenna and above it for more antennas, increasingly with $N_{\mathrm r}$. The Gaussian tail crosses the decision boundary for every $B_1$, while the exact interference cannot cross it with BPSK ($\kappa=1$) and needs $B_1>\tfrac12$ with QPSK, since the squared interference along the axis of a bit, at most $X_1B_1$, must exceed $y/2>X_1/2$. So the Gaussian model gets the type wrong for $\kappa=1$ and the level wrong for $\kappa>1$.

\begin{figure}[t]
\centering
\includegraphics{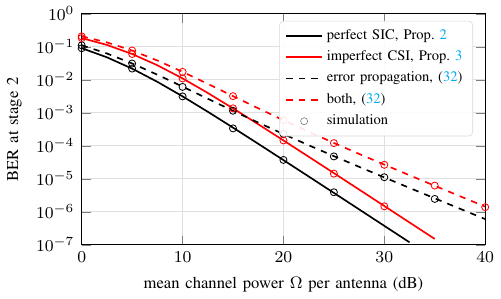}\space\space
\caption{BER of a user at stage~2, two BPSK users with $\Omega_l=\Omega$, $N_{\mathrm r}=2$, $\tau=2$ (Section~\ref{sec:estimation}).}
\label{fig:eptypes}
\end{figure}

\emph{Two causes of imperfect SIC.} Fig.~\ref{fig:eptypes} plots the BER with imperfect CSI, error propagation, or both. At high SNR, imperfect CSI moves the curves up, and error propagation changes their slope. For PSK, imperfect CSI is perfect CSI with the mean powers $\rhob_l/\nu$, $\nu=1+\sum_l\sigma_l^2$ (Section~\ref{sec:esterr}), and $\rhob_l=\Omega_l-\sigma_l^2$ is close to $\Omega_l$ at high SNR; so the BER of the last stage rises by $\nu^{N_{\mathrm r}}$ and that of Proposition~\ref{prop:slope} by $\nu^{\eta}$ (Appendix~\ref{app:slope}). Here $\nu\to1+2/\tau=2$: the solid curve with imperfect CSI lies above that with perfect SIC by $4=\nu^{N_{\mathrm r}}$, and the dashed curves, which contain the terms of both stages, by a factor that tends to $\nu^{N_{\mathrm r}/2+1/4}$. So imperfect CSI costs the power loss $\nu$, and error propagation costs diversity order (Corollary~\ref{cor:prac2}(c)).

\begin{figure}[t]
\centering
\includegraphics{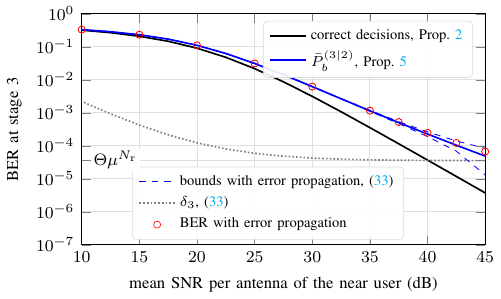}\space\space
\caption{BER at stage~3 with correct decisions and with error propagation, three BPSK users with mean powers $P$, $P/100$ and $P/100$, $N_{\mathrm r}=2$; $\Theta\mu^{N_{\mathrm r}}=3.7\times10^{-5}$ (Proposition~\ref{prop:gap}, $\mu=0.01$).}
\label{fig:bounds}
\end{figure}

\emph{Bounds for the later stages.} Fig.~\ref{fig:bounds} plots the BER at stage~3 for a near user and two far users of equal mean power. With correct decisions, the BER falls with slope $N_{\mathrm r}$, since the last stage has $\kappa=0$. The curve $\bar P_b^{(3|2)}$ of Proposition~\ref{prop:prop} falls with slope $\eta$, as in Corollary~\ref{cor:user}(c): when the near user is decoded first, stages~2 and~3 decode the two far users, and an error at stage~2, where $\kappa=1$, decides stage~3. The term $\delta_3$ of \eqref{eq:twoside} is the SER of stage~1, equal to its BER for BPSK; stage~1 has $\kappa=2$ whichever user it decodes, so $\delta_3$ tends to a floor (Proposition~\ref{prop:floor}(b)). The mean-power gap keeps this floor low: it lies about 5\% below the upper bound $\Theta\mu^{N_{\mathrm r}}=3.7\times10^{-5}$ of Proposition~\ref{prop:gap} ($\Theta=0.37$, by Monte Carlo integration), as the lower bound predicts ($e^{-\mu\bar v/\varrho_1}=0.95$); with a fixed order, the near user always first, $\Theta=0.75$, so dynamic ordering halves the floor at this gap. While $\delta_3$ is below $\bar P_b^{(3|2)}$, the bounds are close and the simulated BER with error propagation lies between them; at higher SNR, they show that its floor is at most that of $\delta_3$.
\section{Conclusion}\label{sec:conclusion}
With dynamic SIC, the ordering gates of the other users are conditionally independent, exactly, given the power of one user, since the users fade independently; so the CHF of the interference is one product of per-user order-gated CHFs, with no density of ordered powers and no sum over decoding orders. With correct decisions and perfect or imperfect CSI, this product gives the exact BER and SER per user and SIC stage; with error propagation and BPSK, it gives the exact BER of stage~2 and two-sided bounds for the later stages. With fixed transmit powers and correct decisions, the normalized peak interference gives a floor at every stage before the last, except BPSK with one weaker PSK user, where the diversity order is $N_{\mathrm r}/2+\tfrac14$ and the Gaussian model predicts a false floor; with error propagation, the last stage of two BPSK users has the same order. So, with three or more users, every user's average BER has a floor; the floor of stage~1 falls with the mean-power gap like a BER of diversity order $N_{\mathrm r}$. Other fading models, exact error rates with error propagation beyond stage~2 of BPSK, asynchronous users and other linear receivers remain open.

\appendices
\section{Convergence and Series Form of the Gated CHF}\label{app:master}

\emph{Average over $y$.} The integrals in the average BER of Theorem~\ref{thm:master} can be taken in either order, since $|\Phi|\le1$ and $|\sin z|\le|z|$ bound the integrand by $\frac2\pi\sum_i|A_i|D_i\sqrt y\,e^{-\omega^2/4}f_0(y)$, and $\E[\sqrt{X_0}]<\infty$.

\emph{The gated CHF \eqref{eq:cor}.} $X_l$ has the density \eqref{eq:gamma}. With $\beta_1=a^2\rhob_l/4$, $\beta_2=y/\rhob_l$, $\lambda=\sqrt{2\beta_1}$ and $x=\rhob_lr^2/2$, $\psi_l$, the mean $\E[\mathrm u(y-X_l)\,\mathcal J_{N_{\mathrm r}}(a\sqrt{X_l})]$, is the integral of $(r/\lambda)^{N_{\mathrm r}-1}re^{-r^2/2}J_{N_{\mathrm r}-1}(\lambda r)$ over $(0,\sqrt{2\beta_2})$. Since the integral over $(0,\infty)$ is $e^{-\beta_1}$ \cite[eq.~(10.22.51)]{NIST2010}, this is $e^{-\beta_1}[1-Q_{N_{\mathrm r}}(j\lambda,\sqrt{2\beta_2})]$, with the generalized Marcum $Q$-function \cite[eq.~(4.60)]{SimonAlouini2005}, entire in its first argument; it is real. Its Bessel series \cite[eqs.~(4.62), (4.63)]{SimonAlouini2005}, with $I_n(j\xi)=j^nJ_n(\xi)$ \cite[eq.~(10.27.6)]{NIST2010}, $\xi=a\sqrt y=2\sqrt{\beta_1\beta_2}$ and $t=\sqrt{\beta_1/\beta_2}$, gives
\begin{equation}
\begin{cases}
e^{-\beta_1}-e^{-\beta_2}\sum_{n\ge1-N_{\mathrm r}}(-t)^nJ_n(\xi), & t<1,\\
e^{-\beta_2}\sum_{n\ge N_{\mathrm r}}t^{-n}J_n(\xi), & t\ge1,
\end{cases}
\label{eq:rayseries}
\end{equation}
real series that decay geometrically once $n>\xi$; both hold for every $t$, and the split chooses the faster one.

\section{Proof of Proposition~\ref{prop:slope}}\label{app:slope}

At stage $N-1$, user $i$, with power $y=\bar yP$, is decoded, user $l$ is weaker and the others are canceled; $\rhob_l=\varrho_lP$. We take perfect CSI first; imperfect CSI is added at the end. With BPSK, $A_0=\tfrac12$ and $D_0=1$, and, for PSK, $\Phi_l^{\mathrm w}=\psi_l$ in \eqref{eq:G}, so Proposition~\ref{prop:stage}, with $\Phi^{(N-1)}=\sum_{l\neq i}\psi_l\prod_{n\neq i,l}\bar F_n$, gives $q_{N-1}(y)P_b(y\,|\,N-1)=\sum_{l\neq i}\prod_{n\neq i,l}\bar F_n(y)\,T_l(y)$, where $T_l$, the part with user $l$ weaker, is
\begin{equation}
T_l(y)=\tfrac12F_l(y)-\frac1\pi\int_0^\infty e^{-\omega^2/4}\sin(\omega\sqrt y)\,\psi_l(\omega;y)\,\frac{d\omega}\omega .
\label{eq:Tdef}
\end{equation}
Steps 1 and 2 find the density of the margin near zero, and Step~3 applies \cite[Prop.~1]{WangGiannakis2003}.

\emph{Step 1: two independent parts.} Write $\hat{\bm h}_i=\sqrt y\,\bm u_i$ and take an orthonormal basis with the first vector $\bm u_i$. Since $\hat{\bm h}_l$ is complex Gaussian with covariance $\rhob_l\bm I$ and independent of $\hat{\bm h}_i$, and $|s_l|=1$, the $2N_{\mathrm r}$ real coordinates of $\hat{\bm h}_ls_l$ in this basis are independent and Gaussian with variance $\rhob_l/2$ \cite[App.~A]{TseViswanath2005}. The first is $Z=\sqrt{X_lB_l}\cos\vartheta_l$, the $I$ of \eqref{eq:margin}. The power of the others, $X_l^{\perp}=X_l-Z^2$, is independent of $Z$, and $X_l^{\perp}/\rhob_l$ is gamma distributed with shape $N_{\mathrm r}-\tfrac12$; since $e^{-t}\le1$ in its density at $t$, with $e^{-t}\to1$ as $t\to0$, its CDF is $F_l^{\perp}(x)\le(x/\rhob_l)^{N_{\mathrm r}-1/2}/\Gamma(N_{\mathrm r}+\frac12)$, with a ratio that tends to $1$ as $x/\rhob_l\to0$. So $X_l=Z^2+X_l^{\perp}$, and, since $\mathcal J_{N_{\mathrm r}}(\omega\sqrt{X_l})$ in $\psi_l$ (proof of Proposition~\ref{prop:ogcf}) is the CHF of $Z$ given $X_l$,
\begin{equation}
\psi_l=\E\big[\mathrm u(y-X_l)\,e^{j\omega Z}\big]=\int_{-\sqrt y}^{\sqrt y}e^{j\omega z}\,f_Z(z)\,F_l^{\perp}(y-z^2)\,dz,
\label{eq:psiZ}
\end{equation}
where $f_Z$ is the Gaussian density of $Z$. So $\psi_l$, here $\Phi_l^{\mathrm w}$, is the CHF of $Z$ on the event $X_l<y$, and Lemma~\ref{lem:gate}(a), given this event, gives $T_l(y)=\E[\mathrm u(y-X_l)\tfrac12\operatorname{erfc}(\sqrt y-Z)]$, the probability of an error with user $l$ weaker.

\emph{Step 2: the margin.} Let $\Delta=\sqrt y-Z$ be the margin, so the erfc term is $\tfrac12\operatorname{erfc}(\Delta)$; user $l$ is weaker when $X_l^{\perp}<y-Z^2=\Delta(2\sqrt y-\Delta)$. The gate gives $Z^2\le X_l<y$, so $\Delta>0$: the bound \eqref{eq:kappa} with $\kappa=1$. Let $\bar\Delta=\Delta/\sqrt P$. Given $\bar y$, its density together with the event that user $l$ is weaker is
\begin{equation}
p_l(\bar\Delta)=\frac{e^{-(\sqrt{\bar y}-\bar\Delta)^2/\varrho_l}}{\sqrt{\pi\varrho_l}}\,\tilde F_l^{\perp}\big(\bar\Delta(2\sqrt{\bar y}-\bar\Delta)\big),
\label{eq:Tl}
\end{equation}
where $\tilde F_l^{\perp}$ is the CDF of $X_l^{\perp}/P$ and $Z/\sqrt P$ has the variance $\varrho_l/2$; neither depends on $P$. By Step~1, with $2\eta-1=N_{\mathrm r}-\tfrac12$, $p_l(\bar\Delta)/(\chi_l\,\bar\Delta^{2\eta-1})\to1$ as $\bar\Delta\to0$, with $\chi_l=e^{-\bar y/\varrho_l}(2\sqrt{\bar y}/\varrho_l)^{N_{\mathrm r}-1/2}/(\sqrt{\pi\varrho_l}\,\Gamma(N_{\mathrm r}+\frac12))$, and, since $\bar\Delta(2\sqrt{\bar y}-\bar\Delta)\le2\bar\Delta\sqrt{\bar y}$, $p_l(\bar\Delta)\le e^{\bar y/\varrho_l}\chi_l\,\bar\Delta^{2\eta-1}$ for every $\bar\Delta$.

\emph{Step 3: the limit given the power.} By Step~1, $T_l(y)=\int_0^\infty\tfrac12\operatorname{erfc}(\sqrt P\bar\Delta)\,p_l(\bar\Delta)\,d\bar\Delta$, the mean of $\tfrac12\operatorname{erfc}(\sqrt{P\bar\Delta^2})$ over $\bar\Delta^2$, whose density near zero is $\tfrac12\chi_l(\bar\Delta^2)^{\eta-1}$, so the slope is $\eta$ by \cite[Prop.~1]{WangGiannakis2003}. Directly, with $u=\sqrt P\bar\Delta$, $P^{\eta}T_l=\int_0^\infty\tfrac12\operatorname{erfc}(u)\,P^{\eta-1/2}p_l(u/\sqrt P)\,du$, whose integrand tends to $\tfrac12\chi_l\operatorname{erfc}(u)u^{2\eta-1}$ and, by Step~2, is at most $e^{\bar y/\varrho_l}$ times this limit; with $\int_0^\infty\operatorname{erfc}(u)u^{2\eta-1}du=\Gamma(\eta+\frac12)/(2\eta\sqrt\pi)$ (by parts and \cite[eq.~(5.9.1)]{NIST2010}), dominated convergence gives
\begin{equation}
P^{\eta}T_l(\bar yP)\to\frac{\Gamma(\eta+\frac12)}{4\eta\sqrt\pi}\,\chi_l>0 .
\label{eq:Tlim}
\end{equation}
Since $\bar F_n(\bar yP)$ and $q_{N-1}(\bar yP)$ do not depend on $P$, \eqref{eq:Tlim} and the first paragraph give the limit in Proposition~\ref{prop:slope}.

\emph{Step 4: mean over the power.} With $\tilde f_n$ and $\tilde{\bar F}_n$ the density and complementary CDF of $X_n/P$, free of $P$,
\begin{equation}
\bar P_b^{(N-1)}=\sum_i\sum_{l\neq i}\int_0^\infty\tilde f_i(\bar y)\prod_{n\neq i,l}\tilde{\bar F}_n(\bar y)\,T_l(\bar yP)\,d\bar y .
\label{eq:slopeexact}
\end{equation}
By the same bound, $P^{\eta}T_l\le e^{\bar y/\varrho_l}\chi_l\Gamma(\eta+\frac12)/(4\eta\sqrt\pi)$, a constant times $\bar y^{N_{\mathrm r}/2-1/4}$, which is integrable against $\tilde f_i$. By dominated convergence and \eqref{eq:Tlim}, with $\chi_l=2^{N_{\mathrm r}-1/2}\Gamma(N_{\mathrm r})\bar y^{1-\eta}\tilde f_l(\bar y)/(\sqrt\pi\,\Gamma(N_{\mathrm r}+\frac12))$, $P^{\eta}\bar P_b^{(N-1)}\to \Upsilon_\eta$, with \cite[eq.~(5.5.5)]{NIST2010} for $\Gamma(N_{\mathrm r}+\frac32)=\Gamma(2\eta+1)$,
\begin{multline}
\Upsilon_\eta=\frac{\Gamma(N_{\mathrm r})}{4\sqrt\pi\,\Gamma(\eta+1)}\\
\times\sum_i\sum_{l\neq i}\int_0^\infty\bar y^{1-\eta}\tilde f_i(\bar y)\tilde f_l(\bar y)\prod_{n\neq i,l}\tilde{\bar F}_n(\bar y)\,d\bar y .
\label{eq:slopeC}
\end{multline}
The double sum is the joint density of the two weakest powers where they are equal; for one antenna it is $e^{-\bar y\sum_n1/\varrho_n}\sum_i\sum_{l\neq i}1/(\varrho_i\varrho_l)$, and for two users there is no product, so the integral is a gamma function \cite[eq.~(5.9.1)]{NIST2010}, which gives \eqref{eq:slope1} and \eqref{eq:slope2}. The terms with $i=0$, divided by $\bar q_{N-1}$ of \eqref{eq:fcond}, give the mean over $f_0(y\,|\,N-1)$ in Proposition~\ref{prop:slope}.

\emph{Imperfect CSI.} For PSK, $\nu=1+\sum_l\sigma_l^2$, $\rhob_l$ is the power of the estimate, and $\operatorname{erfc}(\sqrt P\bar\Delta)$ becomes $\operatorname{erfc}(\sqrt{P/\nu}\,\bar\Delta)$, so Step~3 holds with the SNR $P/\nu$, which gives the factor $\nu^{\eta}$ in \eqref{eq:Tlim} and in $\Upsilon_\eta$. If $\sigma_l$ changes with $P$, $p_l$ and $\nu$ depend on $P$; $\nu$ and $\varrho_l$ are then their limits, and dominated convergence in Steps~3 and~4 holds with the bounds taken at $\sup_P\nu$ and at the infimum and supremum over $P$ of $\rhob_n/P$, positive and finite for large $P$.

\section*{Acknowledgment}
The authors used Claude (Anthropic) for language editing, \LaTeX{} and Python code for Section~\ref{sec:num}, and take full responsibility for the content.

\balance
\bibliographystyle{IEEEtran}
\bibliography{reference}

\end{document}